\documentclass[canadian,american,prl,reprint]{revtex4-2}
\usepackage[T1]{fontenc}
\usepackage[utf8]{inputenc}
\usepackage{amsmath}
\usepackage{amssymb}
\usepackage{graphicx}

\newcommand{\twa}{\omega_0}
\newcommand{\twb}{\omega_1}
\newcommand{\tga}{g_0}
\newcommand{\tgb}{g_1}

\newcommand{\phiket}[2]{\ket{\phi_{#1}^{(#2)}}}

\makeatletter
\usepackage{braket}
\usepackage{xcolor}
\usepackage{soul}
\sethlcolor{yellow}
\soulregister{\cite}{7}\soulregister{\citenum}{7}\soulregister{\ref}{7}

\makeatother

\usepackage{babel}
\usepackage[colorlinks=true,citecolor=blue,linkcolor=blue,urlcolor=blue]{hyperref}
\renewcommand*{\doi}[1]{\href{https://doi.org/#1}{doi:\nolinkurl{#1}}}
\begin{document}
\selectlanguage{canadian}%
\global\long\def\braket#1#2{\Braket{#1|#2}}%

\global\long\def\bra#1{\Bra{#1}}%

\global\long\def\ket#1{\Ket{#1}}%

\title{
Deterministic nonlinear optics in the two-mode Rabi model using
fast automated effective Hamiltonian generation}
\author{Peter A. Rose}
\affiliation{Department of Physics, University of Ottawa, Canada}
\author{Arjendu K. Pattanayak}
\affiliation{Department of Physics and Astronomy, Carleton College, 1 N College Street, Northfield, Minnesota, USA}
\begin{abstract}
Avoided crossings are central to understanding the Quantum Rabi Model
and its generalizations in the ultrastrong coupling regime, where a wide variety of nonlinear optical phenomena emerge in the single- and few-photon limit. Such avoided crossings intrinsically involve treating nearly degenerate energy 
levels. Degenerate perturbation theory is ideally suited to constructing
effective Hamiltonians for the degenerate subspace. We have developed
and released python code that automatically constructs symbolic and numerical effective 
Hamiltonians to arbitrary order in perturbation theory, along with the Wynn/Pad\'{e}
re-summation, and non-perturbative methods for constructing the same effective Hamiltonians
using the des Cloizeaux formulation. We study these nonlinear optical 
phenomena both in the perturbative and non-perturbative regimes.
We show that both the efficiency and rate of a single-photon second harmonic
generation experiment published recently can
be greatly enhanced by taking advantage of resonant enhancement, which is
understood by studying three-way avoided crossings.
\end{abstract}
\maketitle

\section{Introduction}
The ultrastrong coupling regime~\cite{forndiaz2019,friskkockum2019} of the Rabi model~\cite{rabi1936,rabi1937,braak2011} as well as its multi-spin and multi-mode extensions allow for a wide range of nonlinear optical phenomena, which are mediated by counter-rotating dynamics and result in changes in the number of excitations. Kockum et al. (Ref.~\citenum{kockum2017a}) unified perspectives on several prior studies, providing a compelling analogy to macroscopic nonlinear optic -- the crucial differences are that these occur in the Rabi model at large light-matter couplings rather than large electric fields. They called these pheonomena deterministic nonlinear optics (DNLO) since, remarkably, these can occur at the minimum photon limit, and can be engineered to happen deterministically, such that exactly one photon converts into two photons for example. DNLO appears in the single-mode Rabi model as multi-photon Rabi oscillations \cite{garziano2015,ma2015}, which are analogous to multi-photon absorption, and could be used to
generate multi-photon Fock states. Multi-photon Rabi oscillations also appear in the multi-mode Rabi model~\cite{chilingaryan2015, cheng2025}. 
Processes like frequency conversion \cite{kockum2017} and 
$nth$ harmonic generation \cite{kockum2017,koshino2022} can occur at the single-photon limit in the two-mode Rabi model. 
The ultrastrong coupling regime also includes a single photon exciting two atoms \cite{garziano2016}, one excited atom transferring its excitation to two atoms \cite{stassi2017} and preparation of Bell and GHZ states of photons in different modes \cite{macri2018}.  Second harmonic generation at the single-photon limit in flux qubits coupled to two modes of a superconducting waveguide have been recently experimentally realized \cite{wang2025}. Both theory and experiment point towards engineering many familiar nonlinear optical phenomena in cavity systems with precisely and deterministically (quantum coherently) controlled numbers of photons down to single photons.

\begin{figure}
\includegraphics[width=0.7\columnwidth]{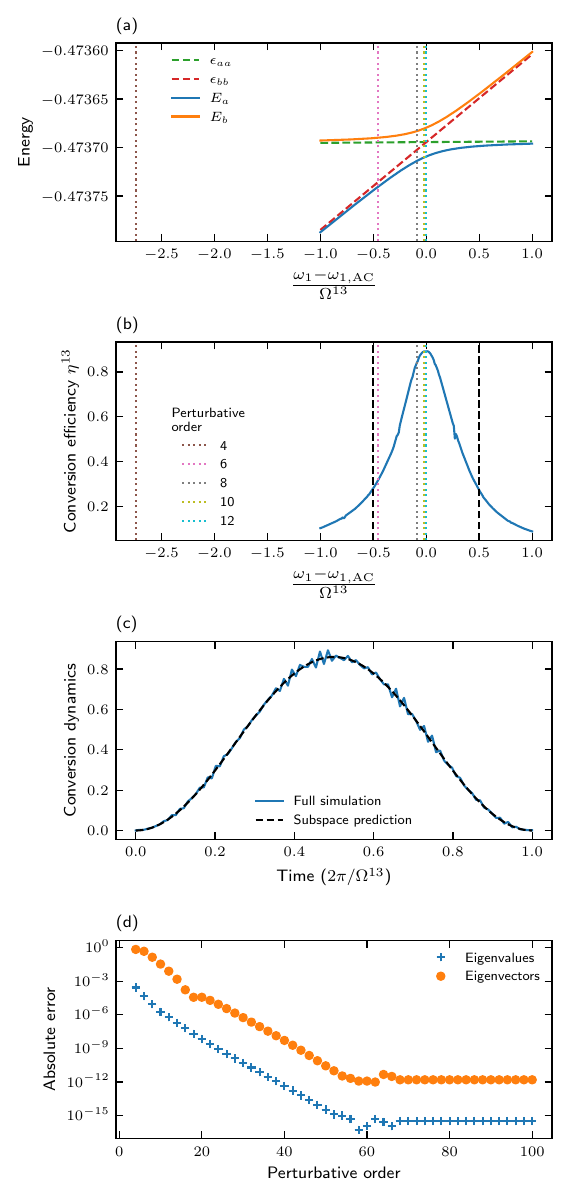}
\caption{Convergence behavior in the two-mode Rabi model.
(a) shows the convergence of the parametric
location of the avoided crossing, found by solving $\epsilon_{aa}=\epsilon_{bb}$ 
for $\twb$ with $\tga=\tgb=0.03,\twa=0.03$. (b) shows the conversion efficiency
as a function of $\twb$, as calculated by diagonalizing the full Hamiltonian
and simulating the dynamics at 100 time points on $[0.4,0.6)\times2\pi/gap$.
(c) shows the numerically exact (blue line) and subspace-only (dashed line)
population dynamics of state $\ket{-,0,3}$, given that the system starts
in the state $\ket{-,1,0}$. The efficiency is the max over 
the shown simulation, which gives the peak value in panel (b). 
(d) shows the convergence of the degenerate subspace spectrum.
The eigenvalues converge as $2j+1$, while the eigenvectors converge as $j$, as
expected from Wigner's 2N+1 rule~\cite{hirschfelder1978}.}
\label{fig:Visualize-convergence}
\end{figure}

DNLO processes have a fundamentally different character than typical Rabi oscillations
because the order of the coupling strength is higher than the order of the AC Stark 
Shift. Linear Rabi oscillations are leading first-order couplings, 
and the AC Stark shift is second-order. Thus Rabi-oscillations 
can usually be seen at the bare
resonance condition where the bare spin and boson have the same frequency, though
the Stark shift (and higher-order corrections) do move the maximum coupling efficiency 
away from the bare resonance. 
In contrast, nonlinear processes are at minimum second-order (e.g. two-photon Rabi 
oscillations) and higher. This means that in most cases second-order shifts will be larger
than the width of the resonance, and thus the resonance does not in general ever occur at the 
bare coupling resonance at all, even in the limit as the coupling goes to 0. 
This brings a numerical challenge on the one hand, which
is that the location of the resonances are in general difficult to find, since they are
narrow, and shifted off the bare resonance. 

The challenge of finding the parametric location of resonances is illustrated in 
Fig.~\ref{fig:Visualize-convergence}. Assuming that we have a Hamiltonian of the 
form $H_0+\lambda V$, where $H_0$ is diagonal, degenerate perturbation theory~\cite{vanvleck1929,lowdin1951,kirtman1968,certain1970,shavitt1980}
starts with
bare unperturbed eigenvectors of $H_0$, $\left\{\phiket{j}{0}\right\}$ that are nearly 
degenerate in their bare energies, and constructs the perturbative basis 
$\left\{\ket{\phi_{j}}\right\}$ that projects the full Hamiltonian onto the 
subspace of interest, producing 
\begin{align}
    H_{D}&=\sum_{k,l}\ket{\phi_k}\bra{\phi_k}H\ket{\phi_l}\bra{\phi_l}\notag\\
    H_{D}&=\left(\begin{array}{ccc}
\epsilon_{aa} & \epsilon_{ab} & \dots\\
\epsilon_{ba} & \epsilon_{bb} &\\
\vdots &  & \ddots\\
\end{array}\right),
\label{eq:H_D}
\end{align}
where avoided crossings are easily identified by solving for where the diagonal
entries are all equal. We provide a short rederivation of degenerate perturbation theory in
Appendix A as a reference, and to lay out notation, following closely
Ref.~\cite{hirschfelder1978}.
This is by far the most efficient way of finding particular avoided
crossings, because it allows for a computationally efficient, targeted search. Diagonalizing
the full Hamiltonian is not only much more costly, but also requires identifying which 
eigenvectors are the "right" ones.  Using a sparse eigensolver reduces the cost relative
to full diagonalization, but once again carries the problem of finding the correct eigenvalues.

In order to both find these resonances, and design systems that
take advantage of them, it is highly desirable to have an efficient method for finding
them. We have developed code based upon degenerate perturbation theory that
allows for finding effective Hamiltonians and their basis vectors in degenerate 
subspaces, and make it available on GitHub. We include the ability to resum the perturbative series using Wynn's epsilon 
algorithm, and therefore can study a wide range of coupling strengths, even beyond the 
radius of convergence. This is similar to Refs.~\cite{roth2010,langhammer2012}, which used
Pad\'e resummation to obtain spectra in nuclear structure calculations. We follow an avoided crossing as a function of coupling strength
all the way into the deep-strong coupling regime~\cite{casanova2010} of $g/\omega>1$, and show that resumming 
the perturbative series allows
us to find the avoided crossing accurately beyond coupling strengths where
the eigenvectors have more than 50\% of their population outside of the subspace,
and the very idea of degenerate subspaces begins to erode.  Resumming allows us to reach
the deep-strong coupling regime of the lower-frequency mode.  Eventually the re-summation
fails, and we fall back on non-perturbative methods.

We benchmark our method against two
interior eigenvalue solvers, as well as an alternative package called 
Pymablock \cite{arayaday2025}, and
show that our method is significantly faster than Pymablock, particularly at high order. We find that
40 orders of perturbation theory are required to maximize the parameter range that we
can study. When performing calculations in floating-point arithmetic, more orders do 
not give additional usable information when re-summing the series.  For small systems
like the ones we study here, QDESH is 50-100 times faster than Pymablock at 40th order.
For larger system sizes, QDESH's advantage grows, and for large enough Hamiltonians Pymablock
cannot calculate high orders, due to memory bottlenecks. However we want to stress that
Pymablock can do things that QDESH cannot, and thus the two methods are complementary.
QDESH requires that the unperturbed Hamiltonian be diagonal. In contrast, Pymablock
can work with an arbitrary unperturbed Hamiltonian. Refs.~\citenum{diotallevi2024,li2022}
both study automatic symbolic effective Hamiltonian generation via 
Schrieffer--Wolff and related transformations, and ref.~\citenum{diotallevi2024} released
the package SymPT, which does the symbolic calculations. Ref.~\citenum{li2022} also
includes a non-perturbative method based on Jacobi iteration.
Apart from QDESH, Pymablock is the only method that
automates numerical perturbation theory for degenerate subspaces.
We present a detailed comparison of computational cost for several
different methods in Appendix~\ref{sec:comparison-to-other-methods}.

Most of the studies of DNLO have applied degenerate perturbation theory,
or other techniques for finding effective Hamiltonians, by hand, in order to obtain
the lowest non-trivial order of $H_D$. Methods used include the James' effective 
Hamiltonian \cite{james2007,gamel2010,shao2017,rosado2023}, adiabatic 
elimination \cite{brion2007,paulisch2014,maity2023} and unitary 
transformations \cite{moon2005}. The generalized rotating-wave 
approximation~\cite{twyeffortirish2007}, and polaronic and squeezing 
transformations~\cite{gartner2022}, have been used to generate effective Hamiltonians
for the quantum Rabi model.
Multiphoton resonances under periodic driving have been studied by 
applying Floquet theory to obtain a time-independent Hamiltonian, followed by
Van Vleck or quasi-degenerate perturbation theory~\cite{hausinger2010,vierheilig2010}.
Ref.~\citenum{huang2026} also studied driven systems via Floquet theory, and 
computed high-precision multiphoton coupling rates and energy shifts
using high-order degenerate perturbation theory. Finding the effective Hamiltonian by hand is an 
excellent strategy for studying low orders and developing intuition and broad
understanding, but is of course not viable for high-order calculations, as
we perform here.  Neither James' effective Hamiltonian nor adiabatic eliminiation 
provide the eigenvectors of the system.  Degenerate perturbation theory as we have 
implemented it does, and this allows us to give good estimates of the efficiency 
of DNLO processes. Previously this efficiency has only been 
studied via decoherence terms expressed in Lindblad form \cite{gamel2010,rosado2023}.
The perturbative eigenvectors allow us to write down simple formulae for the efficiency,
without resorting to open systems calculations, or running expensive simulations with
the entire Hamiltonian. We also show that these formulae eventually fail in the 
deep-strong coupling regime, where full system dynamics are the only way to determine
the efficiency.

To demonstrate the power and utility of this technique, we begin in Sec. II by studying the 
bandwidth of a variety of DNLO processes. In Sec. III, we show how careful
tuning of the coupling strengths can allow taking advantage of the coupling 
enhancement of a resonance with the spin-up state, while simultaneously increasing
the efficiency. We use this understanding to make specific recommendations on how
the coupling strength and efficiency of the recent successful demonstration of
the $1$ photon $\to 2$ photon process in Ref.~\cite{wang2025} can be enhanced. In Sec. IV, we study the
$1$ photon $\to 3$ photon process from small coupling strengths into the deep-strong
coupling regime, showing where the perturbative series diverges, where the re-summation
fails, and where the process ultimately disappears. All of these demonstrate that accurate computation of locations and behaviors of avoided crossings (both 2-level and more) beyond the perturbative regime are of fundamental and technological value. 

\section{Nonlinear Optics in the Rabi Model}

Nonlinear optics appears in the multi-mode Rabi model, which is the single-spin case of
the spin boson model, which we write as
\begin{align}
    H&=H^{(0)}+V\notag\\
    H^{(0)}&=\frac{1}{2}\hbar\omega_{q}\sigma_{z}+\sum_{j=0}^{n_b-1}
    \hbar\omega_{j}a_{j}^{\dagger}a_{j}\notag\\
    V&=\sum_{j}\hbar g_{j}(\cos\theta_{j}\sigma_{x}+\sin\theta_{j}\sigma_{z})
    (a_{j}^{\dagger}+a_{j})
    \label{eq:gen-Rabi-unitless}
\end{align}
where $\omega_{q}$ is the spin (qubit) frequency, $\omega_j$ are the harmonic frequencies,
$g_{j}$ are the couplings, and $\theta_{j}$ parametrize the longitudinal and 
transverse coupling of each mode to the spin. For all of our PT work in the main text, we use a truncation
scheme that is equivalent to the excitation number restricted (ENR) basis from
QuTiP \cite{qutip5}. We discuss convergence, as well as a more flexible and efficient basis trunctation 
strategy included with qdesh in
Appendix~\ref{sec:truncation}. The Hamiltonian in Eq.~\ref{eq:gen-Rabi-unitless} 
uses similar notation to that
of Ref.~\citenum{kockum2017a}. In the case of a flux qubit, $\omega_{q}$ is found by 
diagonalizing the effective two-level system for the flux qubit Hamiltonian. 
When $\theta_{j} =0$ the Hamiltonian preserves parity symmetry. 
In this section, we take $n_b=2$, and work in units
where $\hbar\omega_{q} = 1$.  Unless otherwise noted we take
$g = g_{0} = g_{1}$ and $\theta =\theta_{0}=\theta_{1}$.

The bare eigenstates of $H^{(0)}$ are product states
of the spin and harmonic degrees of freedom, and we write them 
as $\ket{\pm,m,n}$, where $m$ is the number of photons of frequency
$\omega_0$ and $n$ is the number of photons of frequency $\omega_1$.  

We focus here on nonlinear conversion between $\omega_0$ and $\omega_1$, 
and study both the familiar $n^{th}$-(sub)harmonic conversion processes, 
as well as higher-order photon mixing processes. These processes involve 
converting between two product states 
$\ket{-,m+k,l}\leftrightarrow\ket{-,k,n+l}$, where we typically consider
the lowest avoided crossing $k=l=0$. When $m+n$ is even, the process 
conserves parity, and we take $\theta=0$ in Eq.~\ref{eq:gen-Rabi-unitless}. 
If  $m+n$ is odd, the avoided crossing can only occur when parity
symmetry is broken, and we take $\theta=\pi/10$, which increases the bandwidth
of the processes with only a modest decrease in the coupling strength (see 
Appendix~\ref{sec:angle-dependence} for a study of this trade-off).

\begin{figure}
\includegraphics[width=1\columnwidth]{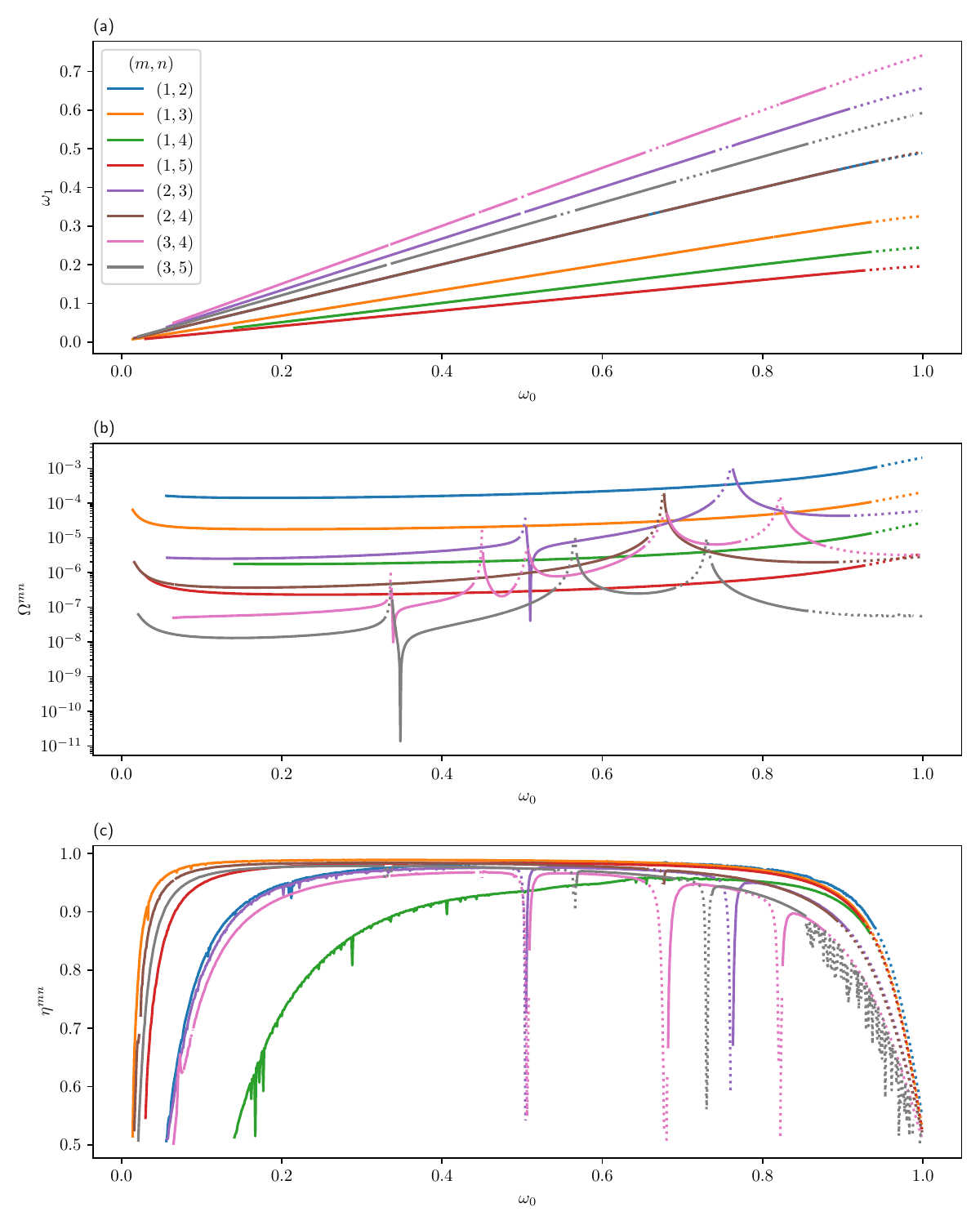}
\caption{Characterization of some of the optical nonlinearities present in
the two-mode Rabi model for $\tga=\tgb=0.03$.
(a) Location of nonlinear processes in $(\omega_{0},\omega_{1})$ space,
which lie very close to the lines $\omega_{1}=\frac{m}{n}\omega_{0}$.
Solid lines indicate parametric regions where the $2\times2$ effective
Hamiltonian converges. Dotted lines indicate where a third level
comes too close, and we must work with a $3\times3$ effective Hamiltonian.
(b) shows the width of the avoided crossing, $\Omega^{mn}$, 
which is also the rate of conversion of $\ket{-,m,0}\leftrightarrow\ket{-,0,n}$, 
as we follow the parametric curve shown in (a). 
(c) shows the conversion efficiency $\eta^{mn}$
for each process}\label{fig:Characterization}
\end{figure}

The avoided crossing occurs between $\ket{\phi^{(0)}_a}=\ket{-,m,0}$ and 
$\ket{\phi^{(0)}_b}=\ket{-,0,n}$. Using quasi-degenerate perturbation theory (hereafter simply referred to as PT), we construct the 
basis $\{\ket{\phi_k}\}$ that projects the full Hamiltonian onto the 
desired $2x2$ subspace.
From the notation of Eq.~\ref{eq:H_D} the avoided crossing occurs at 
$\epsilon_{aa}=\epsilon_{bb}$, 
at which point the energy gap between the two eigenstates is $2|\epsilon_{ab}|$.
We introduce the notation $\Omega^{mn}_{kl}=2|\epsilon_{ab}|$ as the nonlinear
Rabi cycle. We only consider $k=l=0$, and so drop the subscripts, writing only
$\Omega^{mn}$.
For fixed $g$ there exists a parametric curve $\twb(\twa)$ where the avoided
crossing takes place. 
Fig.~\ref{fig:Characterization}(a) shows these parametric curves
for eight different processes, half of which conserve parity symmetry. For the 
relatively small value of $g=0.03$ that we have chosen here, the 
curves are nearly straight lines that are close to $m\omega_0=n\omega_1$, as 
expected. The avoided crossing deviates sustantially from $m\omega_0=n\omega_1$ as the 
coupling strength becomes stronger, as shown in Sec. IV.

At the avoided crossing, the wavefunctions are
\begin{align}
    \ket{\psi_a} &= \frac{1}{\sqrt{2}}\left(\ket{\phi_a}-\ket{\phi_b}\right)\notag\\
    \ket{\psi_b} &= \frac{1}{\sqrt{2}}\left(\ket{\phi_a}+\ket{\phi_b}\right)
    \label{eq:psi-ab}
\end{align}
which we can use to approximate the efficiency of the conversion process. 
The true conversion efficiency is
\begin{equation}
    \eta_{kl}^{mn}=\max_{t}\left|\bra{-,k,n+l}U(t,0)\ket{-,m+k,l}\right|^{2}
\end{equation}
where $U(t,0)$ is the Unitary operator for the full Hamiltonian in 
Eq.~\ref{eq:gen-Rabi-unitless}. Once again we will consider only $k=l=0$, and 
so write $\eta^{mn}$. We calculate this efficiency by using exact 
diagonalization
and simulate the dynamics for a discrete set of t-values, around
the peak transfer efficiency time of $\pi/\Omega^{mn}$. This serves as an external validation of our 
method. We compute an excellent approximation
to this efficiency by projecting the unitary operator onto the degenerate subspace as
\begin{equation}
    \eta_{D}^{mn}\approx\max_{t}\left|\bra{\phi_b^{(0)}}\sum_{r,s\in D}\ket{\psi_r}\bra{\psi_r}U(t,0)\ket{\psi_s}\braket{\psi_s}{\phi_a^{(0)}}\right|^{2},
    \label{eq:eff-proj-D}
\end{equation}
where we have asserted the identity of the zeroth-order states, i.e. that 
$\phiket{a}{0}=\ket{-,m,0},\phiket{b}{0}=\ket{-,0,n}$. This yields that
\begin{align}
    \eta_{D}^{mn}&=\left|\braket{\phi_{a}^{(0)}}{\psi_{a}}\braket{\phi_{b}^{(0)}}{\psi_{a}}-\braket{\phi_{a}^{(0)}}{\psi_{b}}\braket{\phi_{b}^{(0)}}{\psi_{b}}\right|^{2}.\notag\\
    \eta_{D}^{mn}&=\left|\braket{\phi_{a}^{(0)}}{\phi_{a}}\braket{\phi_{b}^{(0)}}{\phi_{b}}\right|^{2}\label{eq:eff-simp}.
\end{align}
where the first line is generally true, and the second line uses eq.~\ref{eq:psi-ab}
and is valid only at the avoided crossing.
We find that this expression for the efficiency usually predicts the true 
efficiency (as computed using the full Hamiltonian) to within about 1\% when
the perturbative series converges, though it underestimates the efficiency 
by more than 1\% for the parity-breaking processes at small $\omega_0$, where
transfer is occurring via states that are not in the subspace. 
A clear example of this underestimation is visible in Fig.~\ref{fig:3_to_4_all_threeways}. 
In the deep strong coupling regime the subspace
efficiency is no longer an accurate predictor of the true efficiency,
which at large coupling strengths is genuinely a property of $H$, rather than $H_D$ (see sec. IV).
Fig.~\ref{fig:ac-continuation-sweep} shows how the subspace prediction degrades with 
increasing coupling strength.
The time dynamics of the full unitary operator $U$ (blue, solid) 
are compared with the dynamics of the projected unitary operator $U_D$ 
(black, dashed) in Fig.~\ref{fig:Visualize-convergence}, giving a visual understanding
of the approximation, which does not capture the fast oscillations due to dynamics
outside of the subspace.

We visualize the coupling strengths, $\Omega_{kl}^{mn}$, and full efficiencies, 
$\eta^{mn}$, in panels (b) and (c) of Fig.~\ref{fig:Characterization}. We have
used perturbation theory to find the avoided crossings, truncating the 
harmonic modes to have a maximum total excitation number $<16$ 
(see Appendix~\ref{sec:truncation} for more on truncation strategies), 
and used full diagonalization with a per-mode box truncation of $18$ to 
calculate the full efficiency as a validation of the method. 
The calculation via full diagonalization of a larger Hamiltonian tests
both perturbation theory and the truncation at the same time.

The efficiency of all of these processes drops as $\omega_0\rightarrow0$, because
for fixed coupling strength $g$ the ratio $g/\omega$ becomes large, allowing
many other processes to compete with the targeted nonlinear one. When $\theta=0$ 
and parity symmetry is conserved, these competing processes are $O(g^4)$. However
when parity symmetry is broken, the efficiency drops as
\begin{equation}
    \eta_D=1-\alpha g^2\sin^2\theta/\omega^2 + ...
\end{equation}
where $\alpha$ depends on $m,n$. For $m=1,n=2,\alpha=28$.
These parity-broken processes have intrinsically lower bandwidth than the parity-
preserving ones. However,
one can increase the small-frequency bandwidth by making $\theta$ smaller.
We have chosen $\theta=\pi/10$, which we show in Appendix~\ref{sec:angle-dependence}
increases the bandwidth, while slightly decreasing the coupling strength.

The efficiency of all of these processes also drops as $\omega_0\rightarrow1$, as
linear Rabi oscillations start to dominate. This effect goes as 
$\left[g\cos\theta/(\omega_0-1)\right]^2$, and so the bandwidth can be increased
somewhat by increasing $\theta$. We show the efficiency and coupling strengths
for the $\ket{\downarrow,1,0}\leftrightarrow\ket{\downarrow,0,2}$ process for 
several different values of theta, as calculated in
Appendix~\ref{sec:angle-dependence}. This provides an example of the utility of $\eta_D^{mn}$,
along with the utility of having symbolic and numerical perturbation theory 
side-by-side.

The efficiency of these processes dips whenever other levels intrude on the 
subspace. It is well known that intruder states decrease the radius of 
convergence~\cite{schucan1972,schucan1973}. As a coupled state from outside of the subspace moves
close to one of the bare subspace levels, the radius of convergence tends to 0, as shown
in Appendix~\ref{sec:radius-of-convergence}.
In many cases the coupling strength peaks in the same locations. In order to study these
intruder cases, we must include the third level in the degenerate subspace, thereby
producing a $3\times3$ $H_D$. In this case we cannot find the avoided crossing 
by solving for $\epsilon_{aa}=\epsilon_{bb}$, but instead minimize
the eigenvalue difference, where the appropriate two eigenvalues are selected by 
their eigenvector projection weight. The parametric regions where we use a $3\times3$
$H_D$ are shown visually by dotted lines in Fig.~\ref{fig:Characterization}(a). 
When the intruder level
couples linearly to one of the subspace members, it creates a broad dip in 
efficiency, which is
seen as $\omega_0\rightarrow1$, wherein the higher frequency mode comes into a 
1-photon resonance with the spin-up state, $\ket{+,m-1,0}$. The increase 
in coupling strength is equally broad. When instead 
the intruder has a non-linear coupling, the dip in efficiency is narrower than
the peak in coupling strength, raising the possibility that nonlinear intruders
may offer a route to increasing coupling strength without loss of efficiency.
This is not the avenue that we investigate.

In the next section we will show that, by separately tuning $g_{0},g_{1}$, we
can gain the full benefit of the increased coupling strength near $m\omega_0=1$,
while simultaneously increasing efficiency slightly over the non-resonant case.

\section{Three-way avoided crossing \label{sec:three-way-avoided-crossings}}
\begin{figure}
\includegraphics[width=0.9\columnwidth]{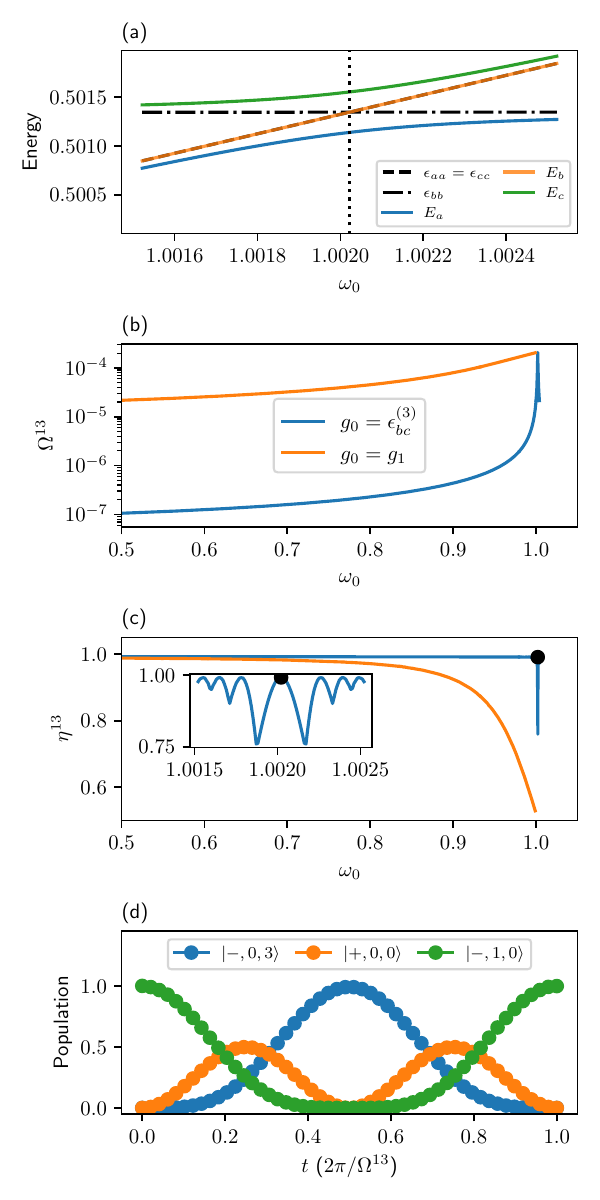}
\caption{Panel (a) shows the eigenvalues and the diagonal entries of $H_D$. The three-way
avoided crossing is marked with a dotted vertical line.
Panels (b) and (c) shows the same gaps and efficiencies, respectively, as shown in 
Fig.~\ref{fig:Characterization} (orange lines), as compared with the gaps and efficiencies 
obtained by matching the 1-photon and 3-photon absorption rates (blue lines). By 
matching the two rates, we can obtain a substantial enhancement in the gap, and therefore
the conversion rate, while increasing the conversion efficiency as compared with the
unmatched case. The inset of panel (c) zooms in on the efficiency close to the three-way 
avoided crossing. The maxima correspond to the case where the two gaps are odd integer
multiples, whereas the minima correspond to the cases where the two gaps are even integer
multiples. Panel (d) shows the dynamics of third-subharmonic conversion at the location
of the three-way avoided crossing. The three lines show the populations projected onto each
bare state involved in the avoided crossing.}
\label{fig:three-way-enhancement}
\end{figure}

In this section we demonstrate that for carefully
chosen values of the coupling strengths $\tga,\tgb$, we can take full advantage
of the increased coupling strength at certain three-way avoided crossings
while simultaneously increasing the efficiency
of the nonlinear process. 

We focus on the threeway resonance that includes the spin up state
with no photons. As such we use the bare basis vectors 
$\phiket{a}{0}=\ket{-,m,0},\phiket{b}{0}=\ket{+,0,0},\phiket{c}{0}=\ket{-,0,n}$,
which gives the effective Hamiltonian 
\begin{equation}
    H_{\mathrm{eff}}=\left[\begin{array}{ccc}
\epsilon_{aa} & \epsilon_{ab} & 0\\
\epsilon_{ab} & \epsilon_{bb} & \epsilon_{bc}\\
0 & \epsilon_{bc} & \epsilon_{cc}
\end{array}\right]\label{eq:H-eff-three-way}
\end{equation}
to lowest non-trivial order, where $\epsilon_{ab}\propto\tga^m$ is the $m$-photon 
Rabi frequency and $\epsilon_{bc}\propto\tgb^n$ is the $n$-photon Rabi
frequency \cite{ma2015,kockum2017}. Including higher-order
terms gives non-zero $\epsilon_{ac}$, corresponding to Feynman diagrams that link
$\phiket{a}{0}$ to $\phiket{c}{0}$ without passing through $\phiket{b}{0}$.
We neglect these higher-order terms in our discussion, but not our calculations.
The higher-order $\epsilon_{ac}$ terms do not change the results of this discussion.

The diagonal elements are
the dressed basis energies up to $m^{th}$ order in $\tga$ and $n{th}$ order 
in $\tgb$. When $\tga=\tgb$, the lower-order process will dominate and suppress
the other process. However, if we can find a set of parameters that satisfy
\begin{align}
    \epsilon_{aa}=&\epsilon_{bb}\notag\\
    \epsilon_{bb}=&\epsilon_{cc}\notag\\
    \epsilon_{ab}=&\epsilon_{bc}\label{eq:three-way-resonance-condition}
\end{align}
the effective Hamiltonian takes on a very simple structure, which yields
three equally spaced energy levels, with energies $E_a=E_\mathrm{deg},
E_b=E_\mathrm{deg}-\sqrt{2}\epsilon_{ab},E_c=E_\mathrm{deg}+\sqrt{2}\epsilon_{ab}$, where
$E_\mathrm{deg}=\epsilon_{aa}$. The associated eigenvectors are
\begin{align}
    \ket{\psi_{a}}&=\frac{1}{\sqrt{2}}\left(\ket{\phi_{a}}-\ket{\phi_{c}}\right)\notag\\
    \ket{\psi_{b}}&=\frac{1}{2}\left(\ket{\phi_{a}}-\sqrt{2}\ket{\phi_{b}}+\ket{\phi_{c}}\right)\notag\\
    \ket{\psi_{c}}&=\frac{1}{2}\left(\ket{\phi_{a}}+\sqrt{2}\ket{\phi_{b}}+\ket{\phi_{c}}\right)
    \label{eq:three-way-eigenvectors}
\end{align}
and we see from the structure of these equations that full resonant
transfer of population from $\ket{\phi_a}$ to $\ket{\phi_c}$ is possible. The
structure of the wavefunctions in Eq.~\ref{eq:three-way-eigenvectors} is the same
as that studied in Ref.~\cite{mercurio2025}.  In that paper, they studied dynamics
that involved only $\ket{\psi_b}$ and $\ket{\psi_c}$. We study here the case
where all three eigenvalues are equally-spaced, and all three eigenvectors
contribute to the dynamics. We also consider the dynamics as we tune away from
the full three-way crossing, while maintaining the two-way avoided crossing between 
$\ket{\psi_a}$ and $\ket{\psi_c}$.

Taking advantage of a three-way avoided crossing offers a tremendous advantage. 
The order of the process
drops from $m+n$ to $n$. In addition, the efficiency is improved over the 
non-resonant case, because the resonant intermediate state is no longer parasitic, since it
is being used to assist the transfer. These advantages are visualized in 
Fig.~\ref{fig:three-way-enhancement} for the case of $m=1,n=3$. We replot the 
efficiency curve from Fig.~\ref{fig:Characterization} in orange, and show in blue the case
where we tune $\twa,\twb$ such that we maintain $\epsilon_{aa}=\epsilon_{cc}$, with 
$\tgb=0.03$ and $\tga$ constant at the value that satisfies 
Eq.~\ref{eq:three-way-resonance-condition}. The resonant enhancement of the three-way
avoided crossing can be seen visually to be roughly equal to the resonant 
enhancement obtained from $g_{0}=g_{1}=0.03$, which comes at the cost of 50\% efficiency. 
The inset of panel (c) shows that
the efficiency is oscillatory near the 3-way resonance, owing to changing constructive
and destructive interference effects, and highlights that the 3-way resonance must
be fine-tuned in order for its full benefits to be obtained. Panel (d) highlights that
the population is being resonantly transferred through the spin-up state.
The improvement is even
more pronounced for the $m=3,n=4$ case, where a seventh-order process becomes
a fourth-order process. We show this and several other three-way interactions in  Fig.~\ref{fig:3_to_4_all_threeways}.

Another exciting possibility that is illuminated by the form of 
Eq.~\ref{eq:H-eff-three-way} is that, with carefully tuned parameters, 
the spin-up state can be converted into the entangled state
$c_a\ket{-,1,0} + c_c\ket{-,0,3}$, where $c_a/c_c$ are related to the ratio
$\epsilon_{ab}/\epsilon_{bc}$. 
It has been previously suggested that if the linear coupling strength $\tga$
could be made small enough, while keeping a sufficiently large $\tgb$, that 
the spin-up state could be a source of three-photon Fock states. 
Indeed the $3\times3$ Hamiltonian makes it clear that
three-photon Rabi oscillations dominate when 
$\tga \ll \sqrt{6}\tgb^3/(2\twb(1-\twb))$.

Further, ref.~\cite{wang2025} demonstrated $1\leftrightarrow2$ photon conversion
driven by a coherent state with on average about 1 photon. They worked
in the regime where the two modes were far detuned from resonance with the
spin-degree of freedom.  In this section we propose three alternative
experimental architectures that could significantly improve both
the nonlinear coupling strength, and the efficiency, by taking advantage
of a three-way avoided crossing. This involves increasing the 
mode frequencies, and optionally decreasing the
spin-gap (without changing the angle $\theta$). 
If the spin-gap is decreased, the coupling strengths 
can remain unchanged.  If the mode frequencies are increased, the coupling
to the higher frequency mode, $g_0$, should be decreased by about 45\%.
If decreasing only one (not both) of the couplings is too difficult,
we show that the couplings can be kept the same, with a cut to the 
optimal efficiency that we predict.  All three options represent real
improvements to both efficiency and coupling strength, and are
summarized in Table 1.  We note that the first alternative (labeled as 'Alt 1') uses coupling strengths that
are outside of the radius of convergence of the perturbative series. We
use Wynn's epsilon algorithm to re-sum the series here, allowing us to 
perform optimization's outside of the radius of convergence. The reported
efficiencies are all computed by propagating the full dynamics at the optimized
point, providing a check on the perturbative + re-summation technique.

\begin{table*}

\begin{tabular}{c|ccccc|cc}
 & $\omega_{q}$ (GHz) & $\omega_{0}$ (GHz) & $\omega_{1}$ (GHz) & $g_{0}$ (GHz) & $g_{1}$ (GHz) & $\eta$ & Coupling strength (GHz)\tabularnewline
\hline 
\hline 
Ref.~\citenum{wang2025} & $20.9\pm6$ & $9.54\pm0.3$ & $4.93$ ($5.11\pm0.15$) & $2.18\pm1.1$ & $2.82\pm0.4$ & 52\% & 0.250\tabularnewline
Alt 1 & $\mathbf{11.9}\pm3.8$ & $\mathbf{13.4}\pm2.0$ & $\mathbf{7.56}\pm1.2$ & $2.18\pm1.3$ & $2.82\pm1.1$ & 64\% & $1.92$\tabularnewline
Alt 2 & $20.9\pm1.5$ & $\mathbf{21.6}\pm1.45$ & $\mathbf{11.4}\pm0.71$ & $\mathbf{1.21}\pm0.71$ & $2.82\pm0.77$ & 81\% & 1.26\tabularnewline
Alt 3 & $20.9$ & $\mathbf{21.6}$ & $\mathbf{11.4}$ & $2.18$ & $2.82$ & 62\% & 1.78\tabularnewline
\end{tabular}\caption{Top row displays the experimental parameters used in Ref.~\citenum{wang2025}. The three
rows below show three possible alternative sets of parameters that
can take advantage of a three-way avoided crossing to improve both
efficiency and coupling strength. Parameters in bold indicate parameters
that must be changed from those used in Ref.~\citenum{wang2025}. Alternate 1 is a
three-way avoided crossing that does not require changing the coupling
strengths. It represents by far the largest coupling strength when
compared to either $\omega_{q}$ or $\omega_{0}$. Alternate 2 has
the highest efficiency, and leave the qubit frequency unchanged. Alternate
3 is not a true three-way avoided crossing, but is instead a detuned
(altered $g_{0}$) version of Alternate 2. We include this suggestion
since changing the coupling strength of one mode, without changing
the other, can be difficult. This third suggestion should allow the
experimental design to remain mostly unchanged, with the only change
being a rescaling of the transmission lines in order to increase both
$\omega_{0}$ and $\omega_{1}$ by a similar factor of about 2.3.
The tolerances on each parameter value indicate how much that parameter
can change while maintaining the efficiency within half of the maximum
value reported. All calculations use the same value of $\theta = 2.5$ rad.}

\end{table*}

\section{Three-way avoided crossing for $3\to 4$ photon resonance}
Each dip in the efficiency in fig.~\ref{fig:Characterization} corresponds to an
intruder state interfering with the desired nonlinear process. However, it is not
always possible to engineer a three-way avoided crossing of the type described in
sec.~\ref{sec:three-way-avoided-crossings}. The reason for this is that it is not
always possible to find a set of parameters for which 
eq.~\ref{eq:three-way-resonance-condition} is satisfied. 

Here we focus on the process $\ket{\downarrow,3,0}\leftrightarrow\ket{\downarrow,0,4}$.
For many of the intruder states, it is possible to engineer a three-way avoided
crossing that allows efficient transfer. However, matching the two coupling rates,
$\epsilon_{ab}=\epsilon_{bc}$ does not seem to be possible for the intruder states
$\ket{+,0,2}$ and $\ket{+,2,0}$.  For intruder $\ket{+,2,0}$, $\epsilon_{ab}$ is 
linear in $g_0$ to lowest order, and $\epsilon_{bc}\propto g_0^2g_1^4$ at lowest order.
Setting aside pre-factors, one can quickly see that $\epsilon_{ab}\neq\epsilon_{bc}$ if
both $g_0,g_1<1$. We were not able to find a solution to $|\epsilon_{ab}|-|\epsilon_{bc}|=0$,
either in the perturbative regime, or using Wynn's epsilon algorithm to re-sum the series. 
Finding a non-perturbative solution usually relies on an adiabatic sweep that begins with
a known perturbative solution, which is also not possible here. Furthermore, beyond the
parameter regime for which re-summation is possible, the efficiencies of individual 
nonlinear processes degrades, and so even if a non-perturbative solution were found, it
would likely not have the desired property of high conversion efficiency.

\begin{figure}
\includegraphics[width=0.9\columnwidth]{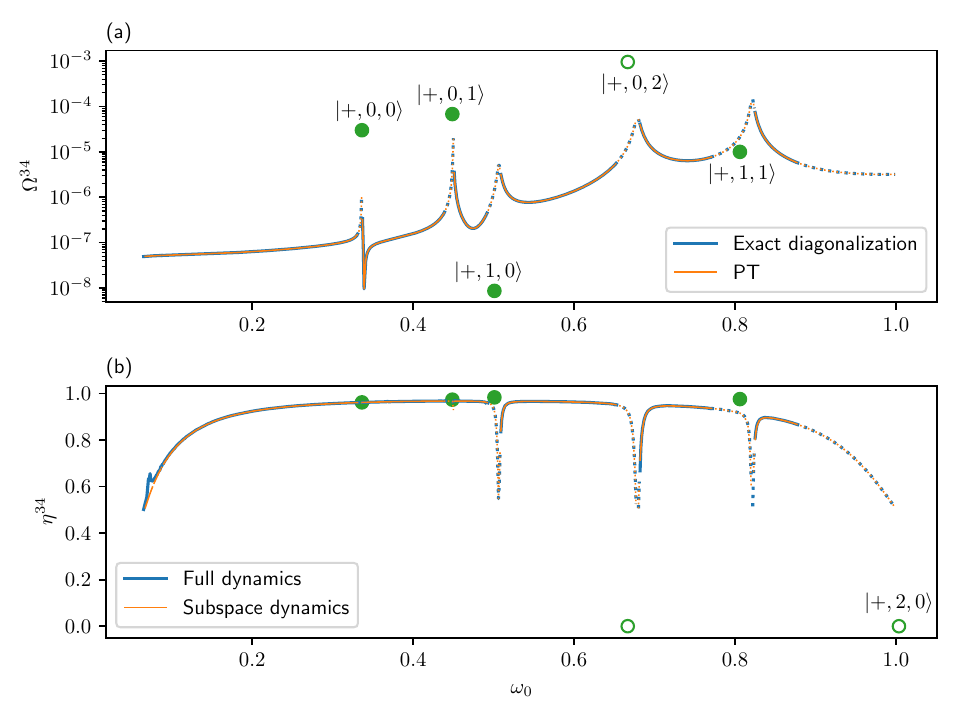}
\caption{(a) Coupling strength $\Omega^{34}$ and (b) efficiency $\eta^{34}$ for the
$\ket{-,3,0}\leftrightarrow\ket{-,0,4}$ process first plotted in 
Fig.~\ref{fig:Characterization}, reproduced here in blue, with a visual comparison with 
the same values as predicted using PT to find the subspace of interest. The couplings
agree to within machine precision, since the eigenvalues can be determined exactly with 
this method. The efficiencies agree to within 1\% except for a small bump in the true
efficiency between $\omega_0=[0.06,0.08]$, where the efficiency gets a boost from non-resonant
processes outside of the degenerate subspace. There is also slightly larger disagreement
around $\omega_0=0.82$. The green circles show the couplings and
efficiencies attainable by taking advantage of three-way avoided crossings.}
\label{fig:3_to_4_all_threeways}
\end{figure}

Fig.~\ref{fig:3_to_4_all_threeways} reproduces $\eta^{34}$ and $\Omega^{34}$ from
fig.~\ref{fig:Characterization}, and also shows the efficiencies and
coupling strengths for the three-way avoided crossings. Filled circles indicate 
locations where the three-way avoided crossing does occur, whereas
open circles indicate locations that do not seem to work. The three-way
avoided crossings involving $\ket{+,0,1}$ and $\ket{+,1,1}$ do not give resonant
enhancements, because they require $\tga$ to be too small, when $\tgb=0.03$, shifting
the location slightly below the expected location in $\omega_0$, and diminishing the
coupling strength dramatically.  Using $\tgb=0.07$ does allow for finding a more
efficient process, closer to the associated spike, both in $\twa$ and in coupling
strength.

\section{Avoided crossings beyond the perturbative regime}
\begin{figure*}
\includegraphics[width=1\textwidth]{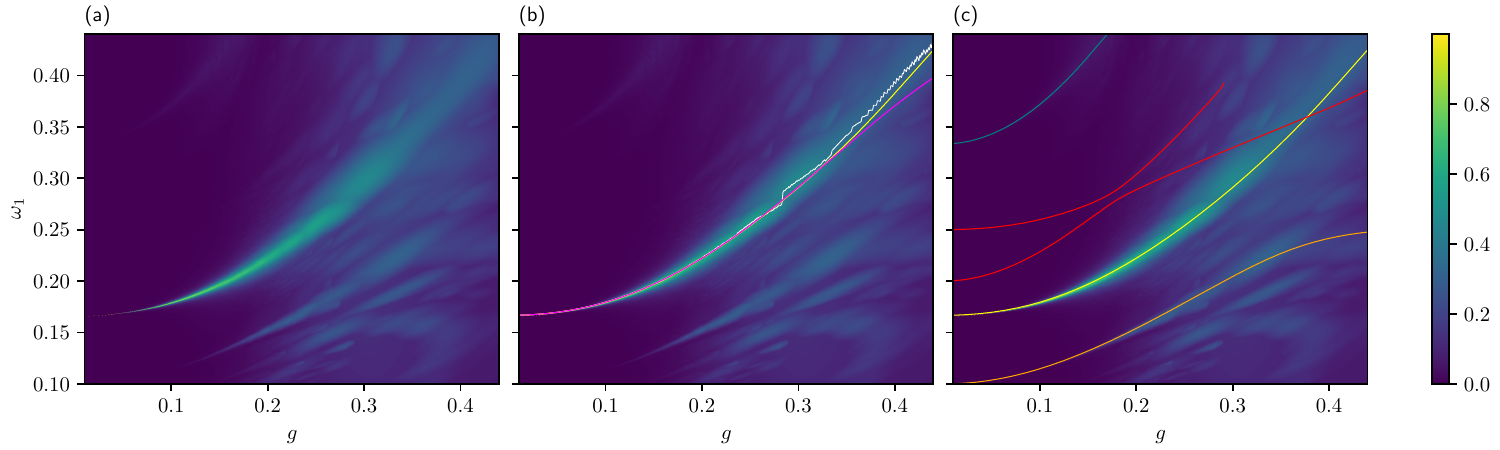}
\caption{
Conversion efficiency from $\ket{\downarrow,1,0}$ to $\ket{\downarrow,0,3}$, calculated
by diagonalizing the full Hamiltonian. Dynamics were calculated at 200 evenly spaced points
on the interval $[0,2\pi/\Omega^{mn}]$, where the gaps are those calculated using scipy's interior
eigenvalue solver, eigsh, and are shown in Fig.~\ref{fig:ac-continuation-sweep}(c).
All panels show the same colormap. The middle panel shows the global maximum location as a 
white line, along with the location of the minimum gap (yellow) and the resonance 
condition (magenta).  The right panel shows the minimum gaps for five different avoided
crossings: 
$\ket{\uparrow,0,0}\leftrightarrow\ket{\downarrow,0,3}$ (teal),
$\ket{\downarrow,2,1}\leftrightarrow\ket{\downarrow,0,5}$ (red, starting from $\omega_1=0.25$),
$\ket{\uparrow,0,0}\leftrightarrow\ket{\downarrow,0,5}$ (red, starting from $\omega_1=0.20$),
$\ket{\downarrow,1,0}\leftrightarrow\ket{\downarrow,0,3}$ (yellow),
$\ket{\downarrow,1,0}\leftrightarrow\ket{\downarrow,0,5}$ (orange),
as found using a continuation sweep with eigsh. Two different resonances are marked with the
same color (red) because they swap visibly at an avoided crossing, close to $g=0.17$. To see
how the efficiency colormap changes with $\theta$, see an interactive notebook in the 
qdesh \href{https://github.com/peterarose/qdesh}{GitHub}
repository. For the efficiency calculations in this figure we truncated the harmonic
oscillator basis on an L$_1$ simplex with a maximum excitation number of 24, which
was found to be sufficient to converge the efficiencies to within $10^{-4}$.}
\label{fig:ac-continuation-sweep-2D-efficiencies}
\end{figure*}

\begin{figure}
\includegraphics[width=1\columnwidth]{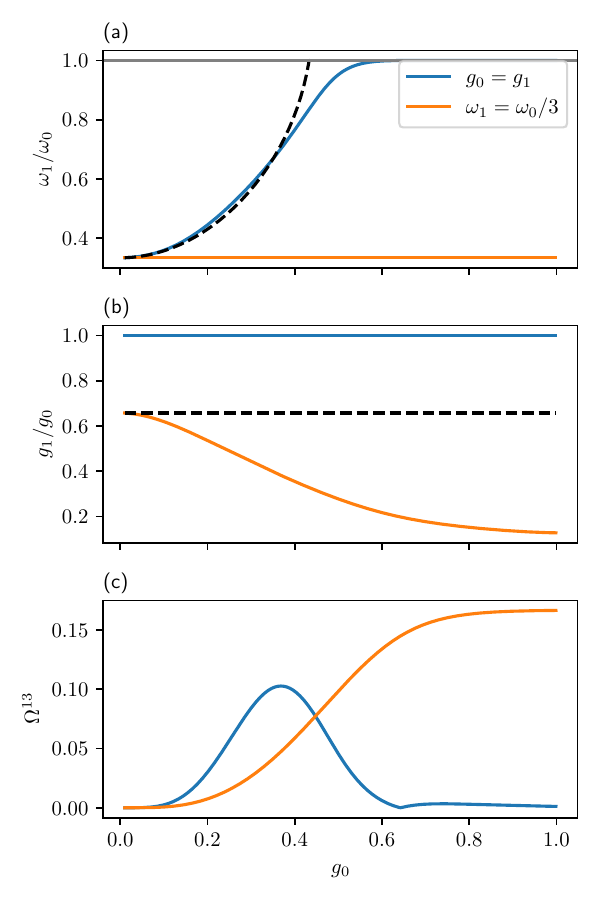}
\caption{Two different parametric curves showing the location of the
avoided crossing between bare states $\ket{\downarrow,1,0}$ 
and $\ket{\downarrow,0,3}$ for $\omega_0=0.5$. When $g_0=g_1$, the AC stark effect causes
$\omega_1$ to deflect upwards.  When we enforce $\omega_1=\omega_0/3$ instead,
the ratio $g_1/g_0$ decreases. In the top panel, the dashed line shows the 
curve defined by Eq.~\ref{eq:ac-stark-effect}. In the bottom panel,
the dashed line shows the 2nd-order prediction for the ratio that preserves
$\omega_0=1/2,\omega_1=1/6$. The prediction is $g_1/g_0=\sqrt{35}/9$.
}\label{fig:two-different-parametric-curves}
\end{figure}

\begin{figure*}
\includegraphics[width=0.95\textwidth]{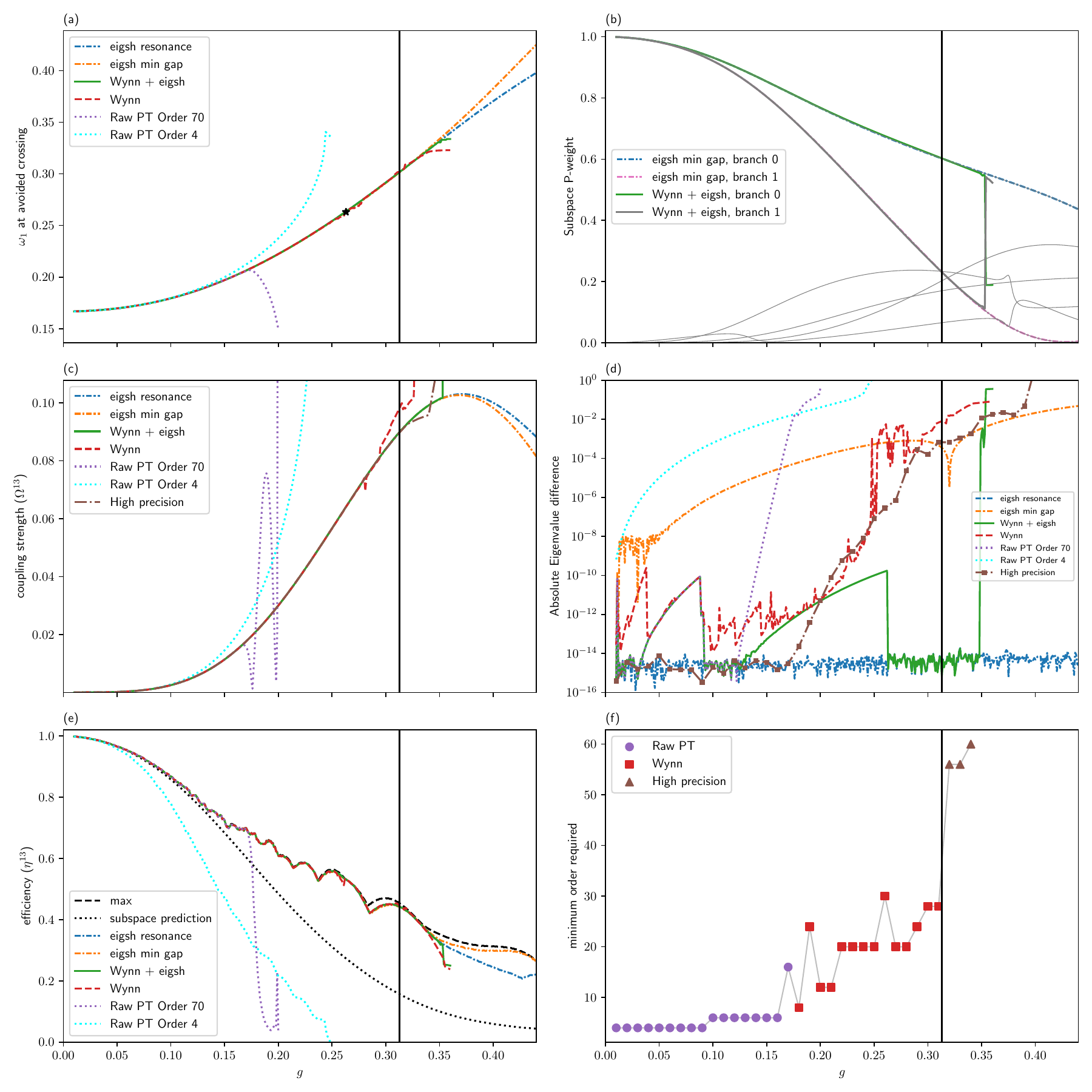}
\caption{Location and properties of the avoided crossing between 
$\ket{\downarrow,1,0}$ and $\ket{\downarrow,0,3}$, as found by various 
numerical methods, gradually sweeping the coupling from $g=0.01$. Method 
eigsh refers to scipy's sparse interior eigensolver, used to find either the
minimum gap, or the resonance condition where the diagonal entries of $H_D$
are equal. Wynn + eigsh refers to first resumming the perturbative series to
find the average eigenvalue energy, and using that for the interior eigensolver.
(a) shows the location of the avoided crossing, and stops shortly after each 
method fails. The minimum gap and the resonance condition are not always in
the same place, as seen visually here. (b) shows the projected weight of the 
two eigenvectors onto the subspace, and
thin grey lines show the same for several other eigenvectors. The vertical 
black line in each plot shows the place where the P-weight of other eigenvectors
becomes larger than the subspace eigenvectors. (c) shows the eigenvalue gap.
(d) shows the largest absolute 
difference of the eigenvalues as compared with exact diagonalization,  using 
$\omega_1$ found by the eigsh resonance sweep. Deviations are therefore both 
due to finding different $\omega_1$, and due to loss of precision in the 
PT methods. (e) shows
the efficiency of conversion as computed with dynamics via full diagonalization, for 
each method at the parametric location it found. The dashed black line indicates
the global maximum conversion efficiency during the time interval $2\pi/gap$, 
as found by using a grid search over a wide range of $\omega_1$ values.
(f) shows the number of terms from the perturbative series needed to converge
the diagonal entries of $H_D$ to within 10\% of the gap size, necessary for 
accurately locating the avoided crossing. 
The qdesh \href{https://github.com/peterarose/qdesh}{GitHub} repository includes 
an interactive jupyter notebook that can produce something very similar to 
this figure for a variety of $m$, $n$, $\theta$, and $\omega_0$. The default
settings, which reproduce most of the features of this figure, take about 2s 
to generate on a MacBook Air. Although the eigenvalues were converged to $10^{-6}$
by truncating the basis at a maximum excitation of 16, the efficiencies required
a maximum excitation number of 24.
}\label{fig:ac-continuation-sweep}
\end{figure*}

We now turn to studying some of the properties of an avoided crossing as we increase
the coupling strength beyond the perturbative regime. With $g=g_0=g_1$, and $\omega_0=1/2$, we calculate
the conversion efficiency $\eta^{13}$ of the process 
$\ket{\downarrow,1,0}\rightarrow\ket{\downarrow,0,3}$, using full diagonalization for $g\in[0.01,0.44]$ and
$\omega_1\in[0.1,0.44]$. The efficiencies are plotted in Fig.~\ref{fig:ac-continuation-sweep-2D-efficiencies}. In
addition, starting at $g=0.01$, and increasing in steps of $\Delta g=0.001$, we find the avoided crossing 
between the states adiabatically connected to $\ket{\downarrow,1,0},\ket{\downarrow,0,3}$ using eigsh, scipy's interior eigenvalue solver~\cite{virtanen2020,lehoucq1998},
using in shift-invert mode.  The avoided crossing is found using two different methods: (a) finding the 
minimum gap between the two eigenvalues, $\min_{\omega_1} {E_b-E_a}$ and (b) finding the value of $\omega_1$ that satisfies
$\epsilon_{aa}=\epsilon_{bb}$.  In this case, since we are using a non-perturbative method, we first find the eigenvectors, and then 
reconstruct $H_D$  using the des Cloizeaux formalism \cite{descloizeaux1960}.

When studying an avoided crossing, there are generally three distinct parametric locations: 
(a) the location of the minimum gap between two eigenvalues, $E_b-E_a$, (b) the resonance 
condition of the effective Hamiltonian $\epsilon_{aa}=\epsilon_{bb}$, and (c) the location of the maximum transfer
between the two bare states $\ket{\phi^{(0)}_a},\ket{\phi^{(0)}_b}$. All three points typically occur close together, and all
three points are shown in the middle panel of Fig.~\ref{fig:ac-continuation-sweep-2D-efficiencies}
as lines: (a) minimum gap (yellow), (b) resonance condition (magenta) and (c) maximum transfer
(white). For the $\ket{\downarrow,1,0}\leftrightarrow\ket{\downarrow,0,3}$ process, we
find that the minimum gap occurs closer to the maximum efficiency than
the resonance condition. This is not a general feature, though, as we
have seen other instances where the resonance condition is closer to
the maximum efficiency location.

As $g$ increases, the ratio of $\omega_1/\omega_0$ at which maximum conversion efficiency
occurs increases, as shown in the left panel of
Fig.~\ref{fig:ac-continuation-sweep-2D-efficiencies}. To understand why, we solve for $\epsilon_{aa}=\epsilon_{bb}$  
up to second order as a function of $g$ to find that
\begin{equation}
    g= \frac{\sqrt{3}\sqrt{-6\omega_1^3 + \omega_1^2+6\omega_1-1}}{2\sqrt{4\omega_1^2+5}},
    \label{eq:ac-stark-effect}
\end{equation}
which is the shift in the resonance condition due to the AC stark effect. The AC stark shift affects 
the state with larger photon number more strongly, pulling
the state $\ket{\downarrow,0,3}$ down in energy more strongly than $\ket{\downarrow,1,0}$. This requires increasing values
of $\omega_1$ for the dressed levels to cross.  The true $\omega_1/\omega_0$ ratio follows eq.~\ref{eq:ac-stark-effect}
fairly closely up to about $g=0.4$, as shown in Fig.~\ref{fig:two-different-parametric-curves}(a). 
 We note that with carefully chosen ratios $g_1/g_0$, we can actually maintain $\omega_1=\omega_0/3$, as shown in
Fig.~\ref{fig:two-different-parametric-curves}.  We do not study this parametric curve in any further
detail, but most of the qualitative features are similar to those presented here for $g_0=g_1$.\\

As $g$ increases, the nonlinear coupling $\Omega^{13}$  increases initially as $g^4$ (cyan line in 
Fig.~\ref{fig:ac-continuation-sweep}(c), and then slows down, eventually reaching a maximum
value close to $g=0.35$.  We believe that the maximum value occurs because the AC stark shift is
gradually pushing the system towards degenerate parameters $\omega_0=\omega_1$, as shown in 
Fig.~\ref{fig:two-different-parametric-curves}(a).  The avoided crossing we
are tracking here is adiabataically connected to a true zero-crossing that occurs for $\omega_0=\omega_1$
at a coupling strength of $g\approx0.64$. This zero-crossing no longer reports on the dynamics of the
$\ket{\downarrow,1,0}\rightarrow\ket{\downarrow,0,3}$. The gap of 0 does not mean that the dynamics cease, and $\omega_0=\omega_1$
is not the maximum efficiency location.  For the parameter range that we display in 
Fig.~\ref{fig:ac-continuation-sweep},  the avoided crossing continues to be either on, or close to,
the maximum conversion efficiency location, as shown in panel (e), as well as in 
Fig.~\ref{fig:ac-continuation-sweep-2D-efficiencies}(b).  

The conversion efficiency 
drops as coupling strength increases, as expected.  Initially this drop can be fully explained by loss
of projection-weight in the subspace, as shown by the fact that the subspace prediction, $\eta_D^{13}$, shown
as a dotted black line in panel (e), follows the true efficiency $\eta^{13}$. The subspace prediction starts to
diverge from the true efficiency around $g=0.15$, before the perturbative series diverges.  At this 
point the true efficiency is always higher than that predicted by $\eta_D$, indicating that a non-negligible
fraction of the transfer is being mediated by processes outside of the subspace.  Nonetheless, the
resonance condition defined by the subspace continues to be very close to the optimal  
efficiency location in parameter space.

At small coupling strength, the conversion efficiency is very high at the
avoided crossing, and does not occur at all elsewhere in parameter space.
However, as the coupling strength increases, the conversion efficiency as
a function of $g,\omega_1$ develops a remarkable number of interesting
features, which are shown in Fig.~\ref{fig:ac-continuation-sweep-2D-efficiencies}.
Although the maximum conversion efficiency continues to occur at or very
near the resonance condition for small to moderate coupling strengths,
the maximum is not always there.  Local maxima appear at many different
values of $\omega_1$, and we have identified some of the brighter features
as being avoided crossings involving other nonlinear processes.  The most
visible feature occurs along the avoided crossing between $\ket{\downarrow,1,0}$
and $\ket{\downarrow,0,5}$, which actually has the largest conversion efficency
between $\ket{\downarrow,1,0}$ and $\ket{\downarrow,0,3}$ for a narrow range of 
$g$. These other resonances allow somewhat efficient conversion because the
coupling is strong enough between all neighbouring states of the same parity.
 
We include Wynn's epsilon algorithm \cite{shanks1955,wynn1956}, 
along with the ability to build Pad\'e
approximants \cite{baker1996}, so as to push beyond the radius of convergence. 
We note that
this re-summation allows us to study some values of $g$ 
in the deep-strong coupling regime. The black star in 
Fig.~\ref{fig:ac-continuation-sweep}(a) shows the smallest value of $g$ for which
$g/\omega_1>1$. Fig.~\ref{fig:ac-continuation-sweep} shows a study of the avoided
crossing for $m=1,n=3,\omega_0=0.5$, using (a) only the 
lowest nontrivial order (in this case 4th order, dotted cyan line), (b) a high-order raw 
summation (purple dotted line), (c) Wynn's epsilon algorithm to re-sum the series (dashed
red line), and (d) Wynn's epsilon algorithm as a seed to Scipy's sparse eigenvalue solver 
eigsh, used in shift-invert mode to find interior eigenvalues (solid green line). We also
show the results of using arbitrary precision arithmetic combined with Wynn's epsilon
algorithm. It is straight-forward to do so using our symbolic implementation of PT, which is built on SymPy~\cite{meurer2017}. However,
it does not improve results substantially. The sparse eigenvalue
solver is non-perturbative, but has the drawback of needing to know in advance
roughly what energies the eigenvalues of interest have. Thus, Wynn's epsilon
algorithm provides a useful seed to eigsh. Finally we compare with both
 non-perturbative adiabatic sweeps first shown in the middle panel of
Fig.~\ref{fig:ac-continuation-sweep-2D-efficiencies} in yellow and magenta. 
We use eigsh as a reference to see
when the various perturbative approaches ultimately fail. One advantage
of the perturbative approach is that it targets states, rather than energies. 
Thus for a given set of parameters, the perturbative method can find $H_D$ without 
knowing in advance roughly where the eigenvalues are.  An interior eigensolver
must know this in order to find the correct eigenvalues.

When using an interior eigensolver like eigsh, if the approximate eigenvalues are
not known in advance, one method of finding the desired 
eigenvalues and eigenvectors is to rank each eigenvector by its projection weight
onto the bare states of interest. When seeking the non-perturbative eigenvectors
that are connected to the bare subspace $D$ spanned by $\left\{\phiket{a}{0},\phiket{b}{0}\right\}$, 
one can search for eigenvectors until one finds the two with the largest projection
onto $D$.  In Fig.~\ref{fig:ac-continuation-sweep}(b), we plot the projection-weights
of the eigenvectors as a function of $g$, The vertical black line in all of the panels
indicates the point at which eigenvectors that are outside of the subspace actually
have larger projection weight than one of the subspace eigenvectors.  At this point,
it would be impossible to locate the eigenvectors of interest non-perturbatively,
without performing an adiabatic sweep.  Remarkably, using Wynn's epsilon algorithm
to re-sum the series allows us to accurately locate the avoided crossing for values of
$g$ beyond this point of projection-weight loss, as shown in 
Fig.~\ref{fig:ac-continuation-sweep}(a). It is worth noticing that even before the 
vertical black line, Wynn's algorithm is no longer giving good accuracy for the gap, 
and so it is quite advantageous to combine re-summation with an interior eigensolver
The re-summed perturbation series allows for finding the resonance, and the 
interior eigensolver allows for obtaining $H_D$ to high accuracy at the resonance 
location.  This is shown in Fig.~\ref{fig:ac-continuation-sweep}(d), where we
show the deviation of the eigenvalues obtained from all of the methods studied. Since
the Hamiltonian is quite small in the truncated space, we compare all methods to a
full diagonalization of the Hamiltonian.  Wynn loses accuracy with increasing $g$. However,
Wynn only needs numerical accuracy on $\epsilon_{aa}-\epsilon_{bb}$ that is better than the 
gap to accurately find the avoided crossing. Fig.~\ref{fig:ac-continuation-sweep}(f) shows
the number of perturbative orders needed for Wynn to find each eigenvalue $E_a,E_b$ with an
accuracy of about one-tenth the gap $2|\epsilon_{ab}|/10$.  This is a rough measure of
how well Wynn can represent $H_D$.  Interestingly, Wynn continues to find the avoided 
crossing beyond the point that its accuracy has degraded below this cut-off. Finding
the avoided crossing requires that $|\epsilon_{aa} - \epsilon_{bb}|$ is minimized at
the correct parameter.  Apparently this continues to be true beyond the condition shown
in Fig.~\ref{fig:ac-continuation-sweep}(f). For the high-precision points, we used
mpmath~\cite{mpmath} to do calculations with 100 digits of precision, and calculated 70 orders of
perturbation theory. Arbitrary precision arithmetic is extremely slow, and so this
calculation was done for the sake of checking whether or not higher precision could
improve the convergence of the epsilon algorithm. Although it does make an improvement,
the improvement is not substantial.

Finally, as discussed above, the parametric locations of the minimum gap, and the resonance
condition $\epsilon_{aa}=\epsilon_{bb}$ are not in general at the same place.  Although it is not visible when 
plotting $\omega_1(g)$, the parametric curves are actually distinct, and this is the reason that the 
minimum gap eigenvalues found by eigsh, shown in orange in 
Fig.~\ref{fig:ac-continuation-sweep}, are different from the resonance eigenvalues found by
eigsh, shown in blue.  The eigenvalues disagree because they correspond to different values of $\omega_1$.

\section{Conclusion}
We have developed a technique for calculating symbolic and numerical
effective Hamiltonians for any time-independent Hamiltonian that can be represented 
using a finite set of basis states, and for which the unperturbed Hamiltonian is
known in a diagonal basis. This is available as code that we have released on
GitHub.  The numerical method is very efficient for a wide range of 
system sizes, with calculation of 20-40 orders taking about the same
time as an interior eigensolver, as measured on a 2024 MacBook Air. 
In all of the systems that we have studied, 40 orders provide the maximum useful
information when working with floating point arithmetic. The re-summation of the
series does not benefit from more orders. 40 orders provides the eigenvalues and
eigenvectors for a wide range of coupling strengths from the perturbative regime
into the deep-strong coupling regime. The accuracy gradually degrades until the
re-summation fails. We are able to internally detect the failure with a reasonable
degree of accuracy. Interior eigenavlue solvers are a useful complementary tool,
allowing us to take a correct, but low-accuracy, result as a seed, and find the
true eiganvalues and eigenvectors to machine precision. They also allow us to 
continue studying these problems once the re-summation fails.  We also include the ability to
calculate effective Hamiltonians from these exact eigenvectors using the 
des Cloizeaux formalism. 
The numerical calculations scale quadratically with total
perturbative order, benefiting from the efficient combination of Feynman diagrams that
occurs when calculating the perturbative wavefunctions.   
The symbolic calculations are
best-suited to the lowest non-trivial order, and possibly several orders higher. 

This technique and code open the door to studying deterministic nonlinear optical processes with 
ease. We have used it to study these nonlinear processes across a wide bandwidth of frequencies,
including parameter regions where other levels intrude on the subspace. We have further shown
how some DNLO processes can be resonantly enhanced by tuning both coupling parameters 
separately, in order to form a 3-way avoided crossing with the spin-up state. 
In this context we have given a practical suggestion for how an experiment that 
demonstrated coupling between 1 and 2 photon Fock states could increase both the coupling 
strength and the efficiency.  Finally, we have studied the $1\rightarrow3$ photon avoided crossing as a 
function of coupling strength, and followed it into the deepstrong coupling regime. We have shown
that re-summing the perturbative series allows for using PT to study some parameters in the 
deepstrong coupling regime.  We have also shown that even in the deepstrong coupling regime,
avoided crossings can find the maximum conversion efficiencies for the $1\rightarrow3$ process. The 
maximum conversion efficiency of $1$ to $3$ photons usually occurs at the avoided crossing 
associated with $\ket{\downarrow,1,0},\ket{\downarrow,0,3}$, but sometimes occurs at other avoided crossings.
Future work will study these DNLO processes in models with more spins and modes.

\begin{appendix}

\section{Quasi-Degenerate Perturbation Theory\label{sec:quasi-degenerate-pt}}
Our approach to find the effective Hamiltonian for nearly degenerate subspaces
uses Van Vleck perturbation theory as formulated by Kirtman \cite{kirtman1968},
Certain and Hirschfelder \cite{certain1970}. We start with a brief re-derivation of the theory to establish notation, and follow the surprisingly under-appreciated paper by Hirschfelder\cite{hirschfelder1978}. We note more broadly that this is an elegant 
approach which follows naturally from standard perturbation theory, and hope to also promote its discussion in textbooks and other resources referencing degenerate perturbation theory. Current standard references\cite{schiff1968} (textbook) and reviews 
\cite{lavagna2025} prescribe an approach to degenerate PT that does not generally work for finding higher order corrections.

This approach seeks, instead of diagonalizing the Hamiltonian perturbatively, to find the basis $\{\ket{\phi_k}\}$ that block-diagonalizes the full Hamiltonian as
\begin{equation}
    H\ket{\phi_{l}}=\sum_{k\in D}\epsilon_{kl}\ket{\phi_{k}}\label{eq:block-diagonal-form}
\end{equation}
where $D$ denotes the $d$-dimensional degenerate, or nearly degenerate, subspace
and we express $H$ in the usual way as the sum of a bare Hamiltonian, $H^{(0)}$
and the perturbation $V$
\begin{equation}
    H = H^{(0)}+\lambda V\label{eq:H0-plus-lambda-V}
\end{equation}
where $\lambda$ acts as a single expansion parameter used 
to group terms, and later set to $1$. This allows us to handle 
multiple perturbations (i.e. couplings to multiple photon modes) on
the same footing, without having to apply PT separately for each 
individual coupling. This yields our expansions for $\epsilon_{jk}$ and $\phi_k$ in powers
of $\lambda$
\begin{equation}
\epsilon_{kl}=\epsilon_{kl}^{(0)}+\lambda\epsilon_{kl}^{(1)}+\lambda^{2}\epsilon_{kl}^{(2)}+...,\label{eq:epsilon-expansion}
\end{equation}
\begin{equation}
    \ket{\phi_k} = \left(\phiket{k}{0}+\lambda\phiket{k}{1}+\lambda^{2}\phiket{k}{2}+...\right)\label{eq:phi-expansion}
\end{equation}

As in standard PT, we begin with the eigenvectors of $H^{(0)}$, which gives
\begin{align}
    \bra{\phi_{m}^{(0)}}H^{(0)}\phiket l0&=\epsilon_{mm}^{(0)}\delta_{ml}\\
    &=E_m^{(0)}\delta_{ml},
\end{align}
where the second line makes it clear that $\epsilon_{mm}^{(0)}$ are the bare 
eigenvalues of $H^{(0)}$, defined as $H^{(0)}\phiket{m}{0}=E_m^{(0)}\phiket{m}{0}$.
Combining Eqs.~\ref{eq:block-diagonal-form} --
\ref{eq:phi-expansion} into one and collecting
terms by order in $\lambda$, yields the iterative definitions for all 
higher order terms
\begin{align}
    \epsilon_{ml}^{(j)}=&\left(E_{m}^{(0)}-E_{l}^{(0)}\right)\braket{\phi_{m}^{(0)}}{\phi_{l}^{(j)}}+\bra{\phi_{m}^{(0)}}V\phiket l{j-1}\notag\\
    &-\sum_{k\in D}\left(\sum_{p=1}^{j-1}\epsilon_{kl}^{(p)}\braket{\phi_{m}^{(0)}}{\phi_{k}^{(j-p)}}\right)\label{eq:epsilon-iterative}
\end{align}
and
\begin{widetext}
\begin{equation}
    \braket{\phi_{m}^{(0)}}{\phi_{l}^{(j)}}=\begin{cases}
\frac{1}{E_{l}^{(0)}-E_{m}^{(0)}}\left(\bra{\phi_{m}^{(0)}}V\phiket l{j-1}-\sum_{k\in D}\sum_{p=1}^{j-1}\epsilon_{kl}^{(p)}\braket{\phi_{m}^{(0)}}{\phi_{k}^{(j-p)}}\right) & m\notin D\\
-\frac{1}{2}\sum_{p=1}^{j-1}\braket{\phi_{m}^{(j-p)}}{\phi_{l}^{(p)}} & m\in D
\end{cases}\label{eq:phi-iterative}
\end{equation}
\end{widetext}
For the normalization condition, we follow ref.~\cite{hirschfelder1978} 
by requiring $\braket{\phi_m}{\phi_l}=\delta_{ml}$ order-by-order, which 
gives Wigner's $2j+1$ convergence for the eigenvalues \cite{hirschfelder1978}.

The effective Hamiltonian is usually considered to be an approximate 
object that is obtained by neglecting off-resonant terms. This version of degenerate PT 
yields in fact an exact object (up to the given order in perturbation theory). Specifically, 
it is in a block-diagonal representation obtained by using the basis 
$\{\ket{\phi}\}$ -- which start as the eigenstates of $H^{(0)}$, and are `dressed' by 
\emph{all} the off-resonant terms of $V$ yielding our effective Hamiltonian as 
\begin{align}
    H_D =& \sum_{m\in D}\sum_{l\in D} \ket{\phi_m}\bra{\phi_m} H\ket{\phi_l}\bra{\phi_l}\notag\\
 =& \sum_{m\in D}\sum_{l\in D} \ket{\phi_m}\epsilon_{ml}\bra{\phi_l}.
    \label{H_D}
\end{align}

The nearly-degenerate perturbation theory of Ref.~\citenum{hirschfelder1978} we 
reproduce in Eqs.(~\ref{eq:epsilon-iterative}, \ref{eq:phi-iterative}) are 
well-suited to simple and efficient automation. We have automated the construction
of symbolic effective Hamiltonians using symbolic python (sympy), which is most useful
for inspecting the lowest non-trivial order, and a few higher-order corrections.
However, for the sake of efficient calculations, we have also automated the 
construction of numerical effective Hamiltonians using the numpy and scipy packages.
When the perturbation Hamiltonian can be represented as a sparse matrix, the computational
cost of each successive order scales linearly with the order, so that calculating
$\epsilon_{ml}^{(j)}$ and $\ket{\phi_{l}^{(j)}}$, given $\epsilon_{ml}^{(j-1)}$ and 
$\ket{\phi_{l}^{(j-1)}}$, scales as $j$.  The total cost of calculating 
$\epsilon_{ml}^{(j)}$ and $\ket{\phi_{l}^{(j)}}$ from 
$\epsilon_{ml}^{(0)}$ and $\ket{\phi_{l}^{(0)}}$ scales as $j^2 N_H$,
where $N_H$ is the dimension of the Hilbert space. This method scales
exponentially with the number of degrees of freedom. For the small system sizes 
considered in this paper, it takes about 0.025s (on a 2024 MacBook Air) to numerically find the location of
the avoided crossing for a 2-fold degeneracy, $\epsilon_{aa} = \epsilon_{bb}$, when
going to 20th-order in perturbation theory. This makes it possible to study degenerate
subspaces in real-time. The perturbative 
expansion does have a finite radius of convergence, which is related to
the smallest non-degenerate energy difference, 
$\min_{l,m}\left|{E^{(0)}_{l}-E^{(0)}_{m}}\right|$, where
$l\in D$ and $m\notin D$. We plot the radius of convergence for all of 
the processes studied in this paper in sec.~\ref{sec:radius-of-convergence} as a function of frequency.

Obtaining machine-precision eigenvalues and eigenvectors via this technique can also be achieved using standard numerical routines. However, the true value of the technique is that we find $H_D$, which allows us to unpack critical details about the resonances we are studying. We also emphasize that the method is not restricted to $2\times2$ 
degenerate subspaces, but can be used for any size of degenerate subspace. We give
an example of a 3-fold degeneracy in the last section. We also note that our method 
is not approximate, except in the truncation of the perturbative expansion. 
All the other techniques, except for unitary 
transformations, involve making the approximation that contributions to the
eigenfunctions from elements outside the degenerate subspace are strictly zero, 
though recent interesting analysis attempts to include such effects via an
effective bath\cite{gamel2010,rosado2023}. In contrast the method here yields the 
wavefunctions represented in the full (if truncated) Hilbert space. This allows us, for example, to find symbolic expressions for the efficiency of the resonant 
interactions, since it lets us consider the participation of parasitic processes. We demonstrate these issues below starting with setting up the Rabi model.

\section{Comparison with other methods\label{sec:comparison-to-other-methods}}

Here we compare QDESH's perturbative and non-perturbative methods, to give 
readers a sense of when each method should be used. We wrote the original
perturbative code ourselves, but it has been greatly improved by Claude. The
non-perturbative engines, based upon SLEPc and PRIMME, were entirely written
by Claude, using scientific literature as a guide, at our direction.
The non-perturbative approach is to use interior 
eigensolvers to first find the eigenvalues and eigenvectors for the subspace, 
and then reconstruct the dressed vectors $\{\ket{\phi}\}$ and the effective
Hamiltonian $H_D$ using the des Cloizeaux formalism. Although both of these
methods (perturbative and non-perturbative) are included in QDESH, this also
constitutes a comparison with the standard alternative to building the perturbative
series. We use three different interior eigensolvers, depending upon the size of
the Hamiltonian. For relatively small Hamiltonians, we use 
shift-invert Lanczos as implemented in scipy's \texttt{eigsh}~\cite{virtanen2020,lehoucq1998}.
Shift-invert Lanczos is fast for small systems, but hits a memory wall for larger
sizes.  Once scipy starts to slow down due to memory requirements (around a Hilbert
space size of 10$^3$), we switch to the Jacobi--Davidson method (JDM)
as implemented in PRIMME~\cite{g.sleijpen1996,stathopoulos2010}
and in SLEPc~\cite{hernandez2005,romero2014}, both with the preconditioner 
described below. SLEPc was 1.2 to 1.6 times faster than PRIMME for the models with 4 or more modes.

JDM finds the eigenvalues of $H$ closest to a target energy $E_t$. We compare two 
choices of target energy: the average of the bare energies and the average of the
dressed energies calculated at second-order in PT. Both PRIMME and SLEPc avoid the
memory-wall of shift-invert Lanczos, because they never factorize $H-E_t$. We use
the QMR and GMRES methods of PRIMME and SLEPc, respectively. Their speed depends 
on an inexpensive approximation to $(H-E_t)^{-1}$, called a preconditioner. 
Our preconditioner, inspired by Ref.~\citenum{helmich-paris2025}, partitions the 
basis into a small dense block, $P$, a much larger block, $Q$, which is replaced 
by the diagonal of $H_{QQ}-E_t$, which we call $\Delta$, as well as the coupling 
block $QP$, which Ref.~\citenum{helmich-paris2025} treats as zero. 
Eliminating $Q$ leaves a small dense matrix for $P$,
\begin{equation}
    S = H_{PP}-E_t-H_{PQ}\Delta^{-1}H_{QP},
    \label{eq:schur-preconditioner}
\end{equation}
which we diagonalize once. For a vector $b$, the preconditioner returns $x$ with
\begin{align}
    x_P&=S^{-1}\left(b_P-H_{PQ}\Delta^{-1}b_Q\right)\notag\\
    x_Q&=\Delta^{-1}\left(b_Q-H_{QP}x_P\right).
    \label{eq:apply-preconditioner}
\end{align}
This is the true inverse of a model which has no couplings within the $Q$-Block.
Eq.~\ref{eq:schur-preconditioner} represents L\"owdin's partitioning~\cite{lowdin1951} at fixed 
$E_t$. $S+E_t$ is the effective Hamiltonian of $P$, up to second order in the
coupling to $Q$. Ref.~\citenum{windom2023} discusses the connection 
between preconditioners and Brillouin--Wigner perturbation theory.
The preconditioner divides by the elements of $\Delta$ and by the eigenvalues of $S$,
so we add a guard on these values, requiring that they are always larger in magnitude
than the largest coupling in the model, $g_{\mathrm{max}} = \max_j |g_j|$. This limit 
affects only the rate of convergence.

\begin{figure*}
\includegraphics[width=1\textwidth]{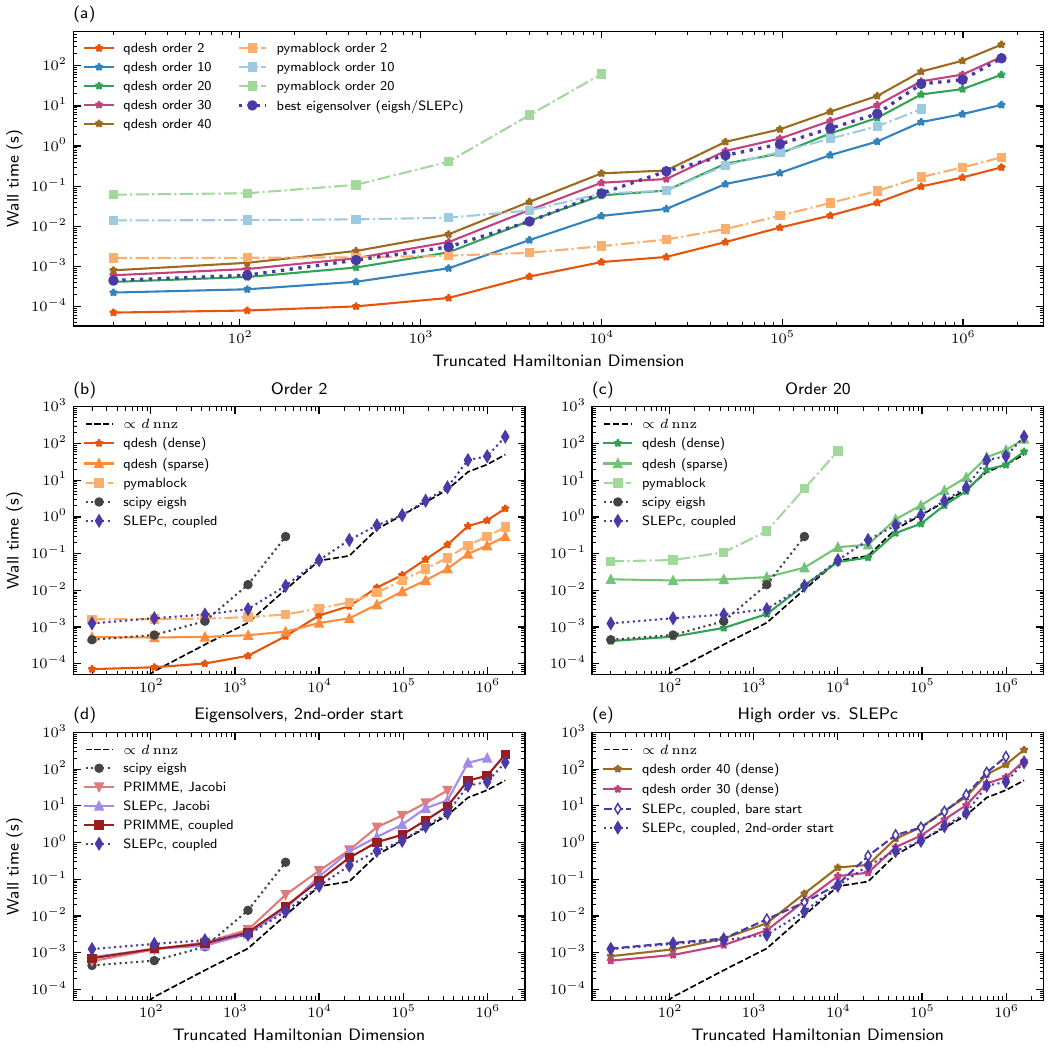}
\caption{Run times of QDESH's perturbative and non-perturbative methods, and of
Pymablock,
on a 2024 MacBook Air with 16 GB of RAM. (a) shows the fastest run times of 
QDESH's non-perturbative (SLEPc's JDM and scipy's eigsh) and perturbative 
(dense or sparse vector storage) methods,  and Pymablock's sparse storage method. 
(b, c) each method side-by-side at orders 2 and 20. (d) comparison of the JDM as
implemented by PRIMME and SLEPc using both a diagonal (Jacobi) preconditioner 
and preconditioner of Eqs.~\ref{eq:schur-preconditioner} and~\ref{eq:apply-preconditioner},
which includes $PQ$ coupling. (e) compares order 30 and 40 PT (dense storage) to the 
SLEPc, with and without the second-order seed from PT. 
The second-order perturbative input reduces SLEPc's run time by a factor of 2 to 5 on
model sizes larger than $4\times10^{4}$ states. All other 
eigensolver runs use second-order PT input, and the run times include the time to 
create the second-order seed.  In (b-e) the 
dashed line is proportional to the number of eigenvalues, $d$, multiplied by the number of nonzero
entries of $H$, nnz. The prefactor of the dashed line is calculated by dividing all of the 
eigensolver times by $d\,\mathrm{nnz}$, and finding the smallest result.  Curves end
when a method runs out of memory or exceeds a 500 s timing cap.}\label{fig:timing-vs-size}
\end{figure*}

Following the concept of expanding the $P$-block discussed in Ref.~\cite{helmich-paris2025},
our $P$-block includes not only
the $d$ states of the subspace, but also additional states whose diagonal energies 
are close to $E_t$, since the diagonal approximation is worst for these states. 
By timing models with up to $10^5$ basis states, we found that a good choice for 
the number of additional states is $\min(2\sqrt{N_H},1000)$. The extra states 
reduced the number of matrix--vector products by a factor of 2 to 3.5 for 
the 9 to 11 mode models in Fig.~\ref{fig:timing-vs-size}. The 
preconditioner affects how quickly JDM converges, but not the accuracy of the 
converged eigenvalues and eigenvectors. QDESH has several methods for checking
whether or not the eigenvectors found are intruders. If intruders are detected,
QDESH expands the number of vectors to find and retries, locking the eigensolver 
with every vector found so far.

All of the ingredients of this preconditioner come from the literature. 
Inverting a dense $P$ block, and treating the $Q$ block as diagonal was 
suggested in ref.~\citenum{wyatt1995} and studied for finding
interior eigenvalues in ref.~\citenum{poirier2001}. Including the coupling between 
$P$ and $Q$, as we do here, gives a form of the generalized Davidson preconditioner described 
by Leininger et al.~\cite{leininger2001}. Finally Eqs.~\ref{eq:schur-preconditioner} 
and~\ref{eq:apply-preconditioner} are a one-level version of the multilevel 
factorization in ref.~\citenum{sleijpen2004}. Although all of these ingredients have
been studied before, they are not always found to be useful and/or practical.
For the problems we study here we find that including the $PQ$ coupling is worthwhile,
reducing runtimes by about a factor of 2 with the 9-11 mode models.

QDESH can also act as a hybrid of these two methods, by 
first performing perturbative calculations to find where the eigenvalues of 
interest are to relatively low accuracy, and then using that information 
(and optionally the eigenvectors) as a seed for the eigensolvers. When the 
eigensolvers have no perturbative input, we find that, for the model systems 
studied here, the break-even point in wall-time comes out at around 20 orders 
for small sizes, and closer to 40 orders for larger sizes. Using only second-
order PT as a seed can speed up SLEPc by factors ranging from 2-5 for large sizes, 
bringing the break-even point there down to about 30 orders. When searching for
resonances, second-order PT can also be used by itself to find a good guess for
an optimizer. Second-order PT, combined with an interior eigensolver, can be a 
powerful combination. We have found that 40 perturbative orders is the sweet spot for 
maximizing the range of values of $\lambda$ that can be studied. Since a single
perturbative calculations allows study of an entire range of parameters, we 
recommend that users start with the perturbative calculation. Beyond the radius
of convergence, the precision of the perturbative calculation drops, and so
once points of interest along the $\lambda$ curves are identified, it can be
useful to use the interior eigensolver to find $H_D$ to high precision at those
points of interest. If only individual points are ever needed, second-order PT
plus an eigensolver is likely the best choice.

Our interior eigensolvers bring together standard implementations of JDM with a 
preconditioner based upon established literature. We then combine it with perturbative
inputs, which further enhances its operation. Each ingredient is useful for large sizes. 
SLEPc is 2-4 times faster for 7-13 modes with our preconditioner 
than it is with a Jacobi (diagonal) preconditioner 
(Fig.~\ref{fig:timing-vs-size}(d)). The second-order PT seed gives it a further 2-5 times boost
for 8-13 modes (Fig.~\ref{fig:timing-vs-size}(e)).

We include a
dashed black line proportional to $d$ times the number of non-zero entries of $H$ (nnz), 
in order to show how the methods scale in Fig.~\ref{fig:timing-vs-size}(b-e). We obtain
the prefactor by finding the SLEPc time that is smallest, after dividing by $d\,\mathrm{nnz}$.
SLEPc, seeded by second-order PT, stays within a factor of 3 of this line from 5-14 modes, 
which is a 400-fold increase in the model size, staying within a factor of 2 of the QDESH
order-30 runtimes. Scipy's \texttt{eigsh} is always at least 4 times slower than this 
scaling line, due to overhead (small sizes) and fill-in (large sizes).

We note here that we do not claim to have the most efficient interior eigensolver. We did not 
compare it with contour-integral or polynomial-filter methods.
We have included in the documentation an example of how
users can bring their own eigensolver, and still beneft from perturbative seeds and the des 
Cloizeaux formalism included in QDESH.

We also compare with Pymablock~\cite{arayaday2025}, the closest general-purpose
package that computes quasi-degenerate perturbation series numerically to
arbitrary order. Pymablock is more general than QDESH.  QDESH requires that $H_0$
be diagonal. In contrast Pymablock can work with $H_0$ in any basis, so long as
the eigenvectors of the targeted subspace are known. The two codes are 
complementary, and the comparison here shows what each method costs at high order,
not which code is better.

All methods were run on the same Hamiltonian. We used the single-spin, multi-mode
spin-boson model:
\begin{align}
    H&=H^{(0)}+V\notag\\
    H^{(0)}&=\frac{1}{2}\hbar\omega_{q}\sigma_{z}+\sum_{j=0}^{n_b-1}
    \hbar\omega_{j}a_{j}^{\dagger}a_{j}\notag\\
    V&=\sum_{j}\hbar g_{j}(\cos\theta_{j}\sigma_{x}+\sin\theta_{j}\sigma_{z})
    (a_{j}^{\dagger}+a_{j})
    \label{eq:gen-Rabi-unitless-app}
\end{align}
and vary the number of bosons, $n_b$ from 1 to 14. We set all of the coupling 
constants $g_j = 0.04\omega_q$, and use linearly-spaced frequencies 
$\omega_j\in[0.1,0.6]\omega_q$.  We used a standard excitation-number truncation
with a total quanta of 9 or less. We find that the eigenvalues of the subspace
are converged to an accuracy of better than 10$^{-3}$ with respect to basis-truncation 
for all of the models that we tested. We did not test the convergence on the largest 
three models (see Appendix~\ref{sec:truncation} for more on basis truncation).  At each
order we tested that the eigenvalues found by QDESH agreed with those found by
Pymablock to machine precision. Further, we tested that each perturbative order
matched to machine precision. For the JDM method, we use a residual tolerance of 
$10^{-8}$, relative to the norm of $H$. The error in an eigenvalue is second order in the
residual, and so is much smaller than $10^{-8}$. We selected this tolerance by varying the 
tolerance and comparing to order 80 PT calculations on some of the smaller model sizes,
choosing a tolerance for which both methods converged to machine precision.
PRIMME and SLEPc agree to within $5\times10^{-14}$ for every model.
At each order, we found that 40$^{th}$-order
PT agreed with JDM to within $10^{-11}$, except for the three largest sizes. At $N=12$ modes,
the deviation was $<10^{-9}$. This was determined to be PT error, because 
increasing to order 52 achieves better than $10^{-11}$ agreement, and increasing
to order 72 achieves better than $10^{-14}$ agreement. At $N=13,14$ modes, the deviation
was $<10^{-10},<7\times10^{-6}$, respectively. These were also attributed to PT error.
$N=14$ modes, with the largest error, also had the smallest radius of convergence, $1.3g$. 
Thus we attribute the larger
disagreement entirely to decreasing accuracy at order 40 of PT.
At these couplings, the series still converges, 
though often Wynn's epsilon algorithm gives a higher precision answer. Outside
of the radius of convergence, the achievable precision degrades with 
increasing $g$ (see Fig.~\ref{fig:ac-continuation-sweep} to see the degradation).

\begin{figure}
\includegraphics[width=1\columnwidth]{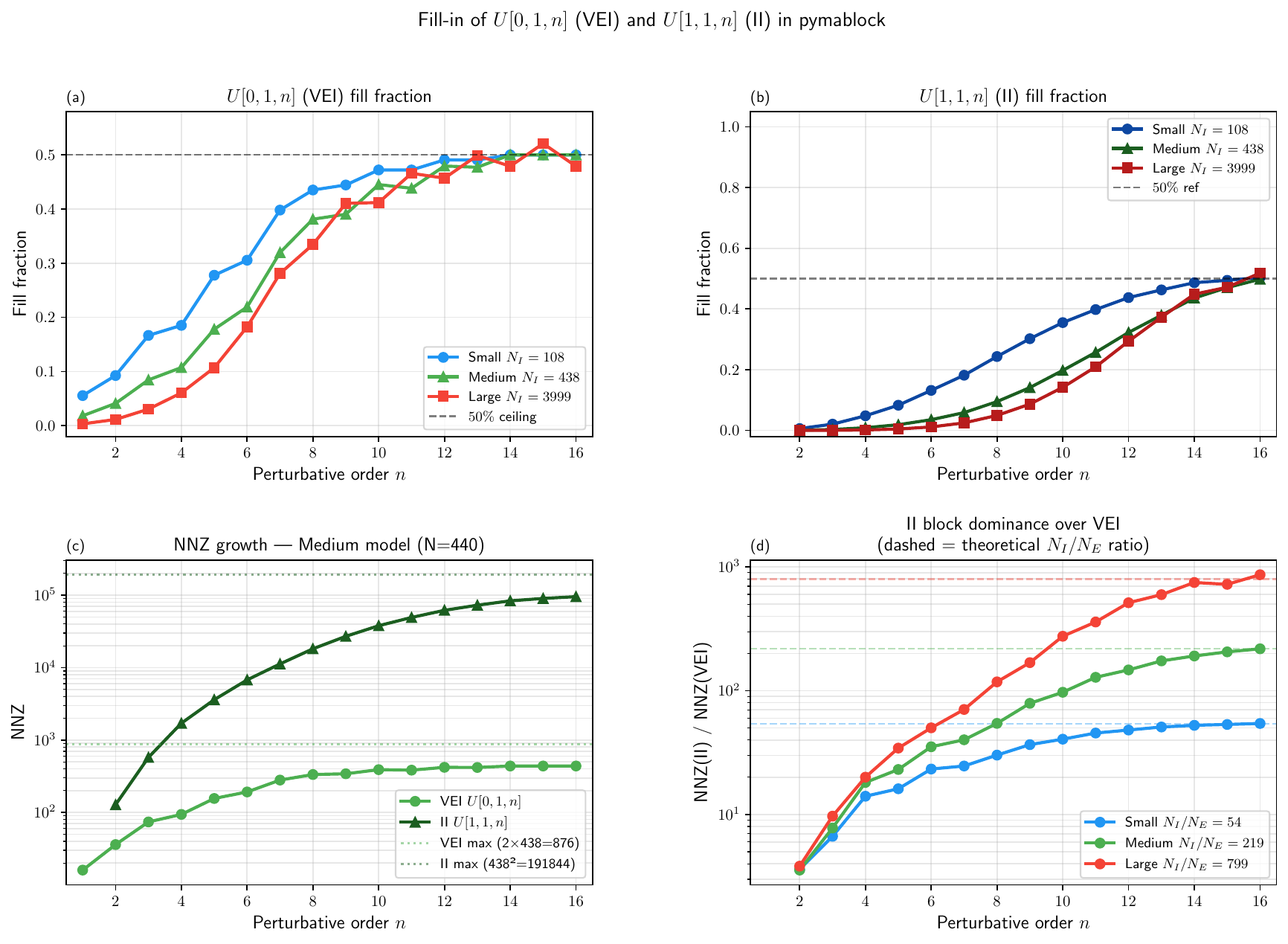}
\caption{Pymablock's generality comes at a cost. It can perform perturbative 
calculations with an $H_0$ that need not be diagonal. However, this generality
requires working with perturbative matrices (the implicit block) that gradually
fill in order by order. At low order, the implicit block does not add substantial
cost. However, if one would like to do high order calculations, as we do here,
Pymablock is much slower, and will run out of memory for large systems.}
\label{fig:Pymablock-fillin}
\end{figure}

\begin{figure}
\includegraphics[width=1\columnwidth]{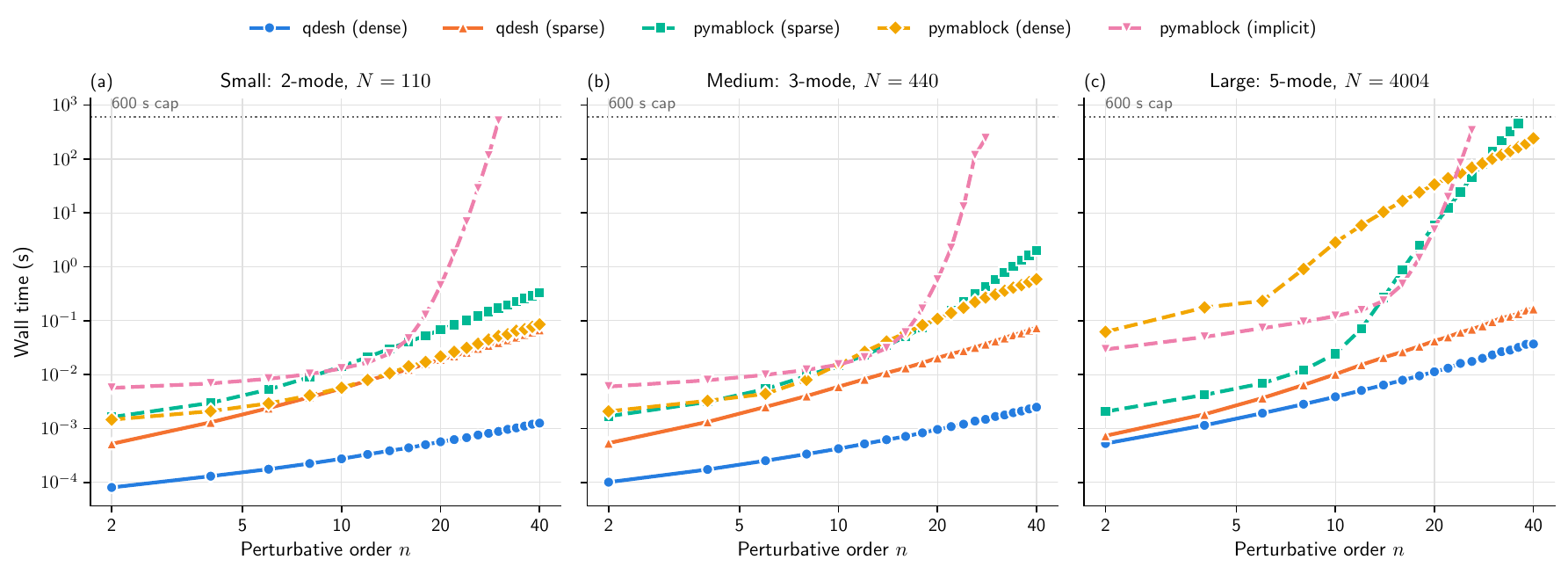}
\caption{Timing comparison of Pymablock and QDESH for three different model
sizes. We tested Pymablock with sparse input $V$ as well as dense input $V$, 
and in implicit mode, in order to compare to all of its potential methods. We
compare against QDESH with dense storage of the dressed vectors $\left\{\phiket{j}{n}\right\}$, 
and sparse storage of the dressed vectors. QDESH always keeps $V$ sparse, regardless
of the dressed vector storage.} \label{fig:timing-vs-order}
\end{figure}

The cost of each new order in QDESH scales linearly with order, so the total
cost of calculating order $n$ scales quadratically with $n$. The cost also
scales with the cost of sparse matrix--vector products, and we do find that
the cost of QDESH at a given order scales roughly as the number of subspace
vectors, $d$, times the number of non-zero entries of $V$ ($\mathrm{nnz}(V)$). In prinicple
Pymablock's grows in exactly the same way.  However, Pymablock suffers from
fill-in of the implicit block, which is roughly the size of the original 
Hamiltonian.  This leads to a much steeper scaling with order $n$, until the
implicit block saturates (at 50\% fillin, for the same reason that the 
perturbative basis vectors in QDESH reach 50\% occupation for each order).
This fill-in is shown in Fig.~\ref{fig:Pymablock-fillin}, and the resulting
scaling at high-order is shown in comparison with QDESH in Fig.~\ref{fig:timing-vs-order}.
We note that with dense input there is no fill-in transition, but each product costs
$O(N^2)$ from the first order. We tested Pymablock with dense input as well in
Fig.~\ref{fig:timing-vs-order}.

QDESH is very well-suited to going to high order, because
it does not ever deal with dense objects of the dimension of the full Hilbert space.
For high-order calculations, QDESH hits a memory wall before interior eigenvalues solvers,
because each order requires $d$ eigenvectors, which are the full size of the Hilbert Space.
To help combat this problem, we have implemented a sparse version of the algorithm that
stores all perturbative eigenvectors in sparse format. This helps to keep the
computational cost and memory budget down for low-to-moderate order in perturbation
theory. However, eventually at high enough order, one expects each perturbative 
wavefunction to have weight in a substantial fraction of the basis, so long as 
the basis is well-chosen. If high-order wavefunctions are not filling the selected
basis, it is likely an indication that the basis should be truncated. In the Rabi model, 
each order can fill at most 50\% of the states, with each order alternating between
which half is occupied.  When parity symmetry holds, this would come down to 25\% 
per order (for a total of 50\% for the summed wavefunctions). However, we first 
remove the opposite parity sector from the Hamiltonian, so as to avoid wasted
space, as well as unwanted zero-crossings in the full space.  We show in 
Fig.~\ref{fig:timing-vs-size} a comparison of the wall-time of each method at 
various orders (where applicable). In panel (a), we display the faster
of QDESH's sparse or full basis-vector storage, and show the faster of scipy's eigsh 
and JDM using SLEPc. Panels (b) and (c) show which method is faster at orders 2 and 20.
For QDESH's PT methods, the switch between sparse vector storage and dense vector 
storage depends upon the model size, and happens around order 10 (not shown).

\section{Radius of convergence\label{sec:radius-of-convergence}}
\begin{figure}
\includegraphics[width=1\columnwidth]{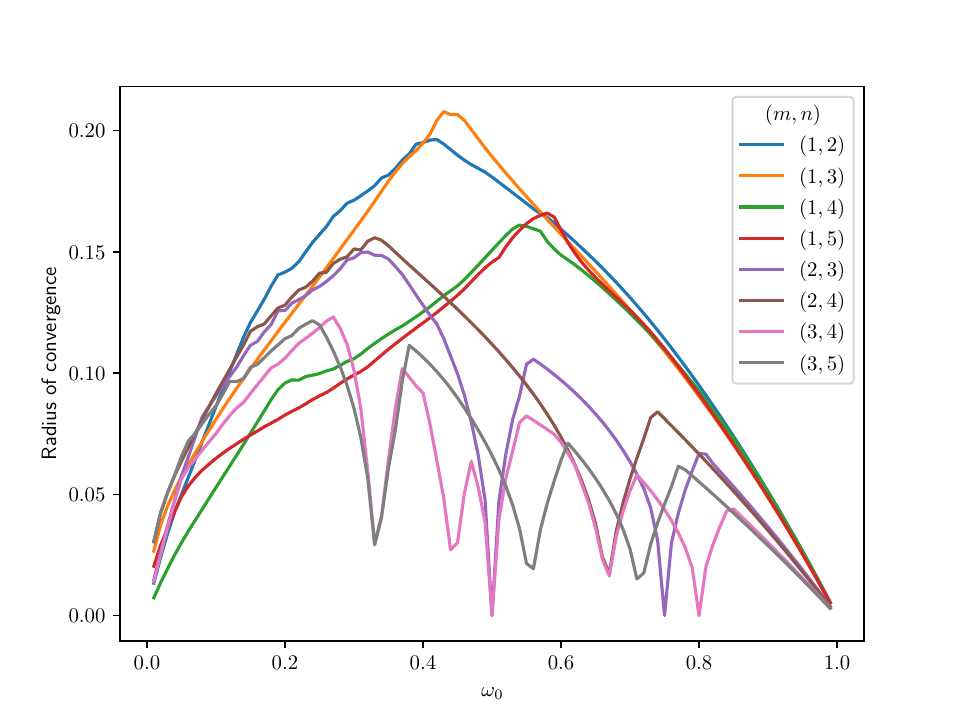}
\caption{Shows the frequency-dependent radius of convergence for the $2\times2$ subspace 
over all the values of $\omega_0$ shown in Fig.~\ref{fig:Characterization}, but with 
$\omega_1=m\omega_0/n$ set to the bare degeneracy. Each dip in the radius of convergence
corresponds to one or more intruder levels, and can usually be increased by including that 
intruder in the subspace. Although we do not show the radius of convergence for the 
expanded subspaces here, including intruders is the method used to obtain the dotted
lines in Fig.~\ref{fig:Characterization}.} \label{fig:radius-of-convergence}
\end{figure}

The radius of convergence of the DNLO processes that we study in the main text
vary across the bandwidth that we show in Fig~\ref{fig:Characterization}. 
The radius of convergence shrinks 
to 0 whenever an intruder state's bare energy comes into precise degeneracy with
one of the bare energies of interest. This can be overcome by including the intruder
state explicitly in the subspace. As we show in Fig~\ref{fig:Characterization}, 
we are able to successfully
study the DNLO process in the perturbative regime near intruder states by including
the intruders. The radii of convergence are shown in Fig.~\ref{fig:radius-of-convergence}.
To calculate the radius of convergence we calculated $j=40$ perturbative orders, using
an L1 simplex with unequal vertices (see Appendix~\ref{sec:truncation} for more about
truncation schemes). For each pair $(m,n)$ we
truncated the two modes at $(N_{0,\mathrm{max}},N_{1,\mathrm{max}}) = (m+1+j/2,n+1+j/2)$.
This is the smallest truncation that is exact for perturbative calculations of
$H_D$ through order $j$. This ensures that we are studying properties of the series itself,
without mixing in properties of the truncation scheme. We calculate the norm of each 
perturbative matrix $\epsilon^{j}_{ab}$, and average over two non-zero orders, in this 
case $j$ and $j+2$. Finally we fit the log of the resulting envelope to a line, $y=mx+b$. 
The radius of convergence is then defined as $e^{-m}$.

\section{Angle dependence of the efficiency bandwidth\label{sec:angle-dependence}}
\begin{figure}
\includegraphics[width=1\columnwidth]{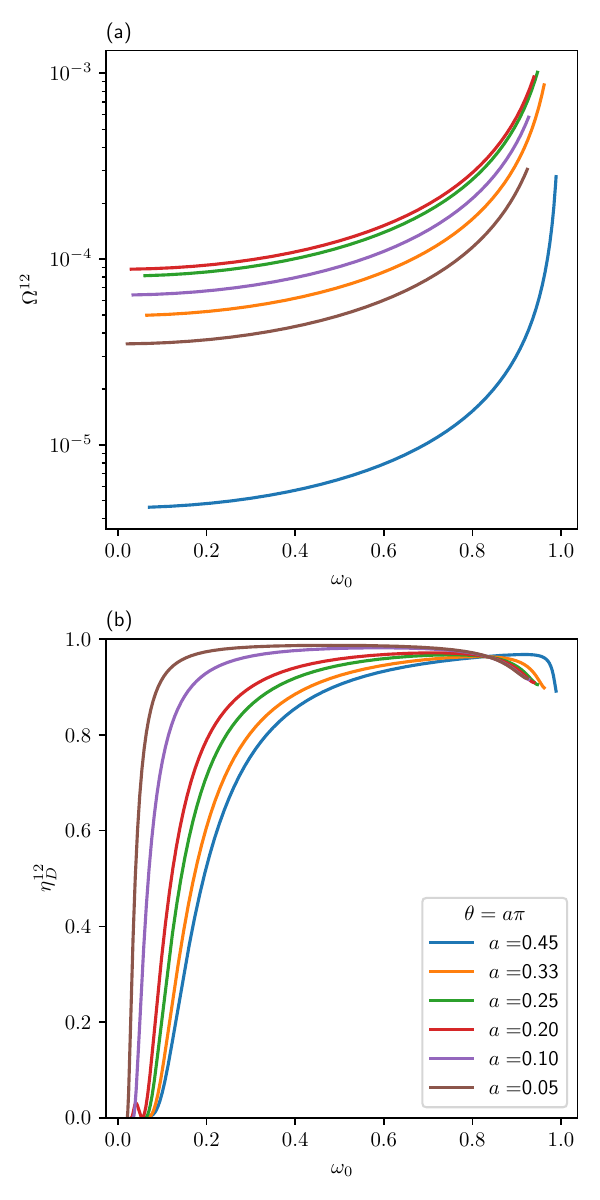}
\caption{Efficiency and coupling strength as a function of $\omega_0$ for 
$\omega_1=\omega_0/2$, $g_0=g_1=0.03$, and various values of $\theta$. 
For this calculation we used fourth-order perturbation theory, and did not 
find the avoided crossing. Rather we imposed the effect of the avoided 
crossing by using the formula from Eq.~\ref{eq:eff-simp}.
At lowest order the coupling goes like $\sin\theta\cos^2\theta$}\label{fig:optimizing-110-102}
\end{figure}

As discussed in the main text, when parity symmetry is broken, 
the low-frequency efficiency decreases like $1-\alpha g^2\sin^2\theta/\omega_0^2$, and
the efficiency near $\omega_0=1$ decreases like 
$1-\beta g^2\cos^2\theta/(1-\omega_0)^2$, where $\alpha$ depends upon
$m,n$ and $\beta$ depends only on $m$. We visualize the efficiency,
calculated up to fourth-order in PT as a function
of $\omega_0$ here in Fig.~\ref{fig:optimizing-110-102}. Similar to the 
calculations of the radius of convergence, here we used a truncation scheme of
an L1 simplex with vertices $(N_{0,\mathrm{max}},N_{1,\mathrm{max}}) = (m+1+j/2,n+1+j/2)$,
which in this case is $(N_{0,\mathrm{max}},N_{1,\mathrm{max}}) = (4,5)$.

\section{Model truncation\label{sec:truncation}}
\begin{figure}
\includegraphics[width=1\columnwidth]{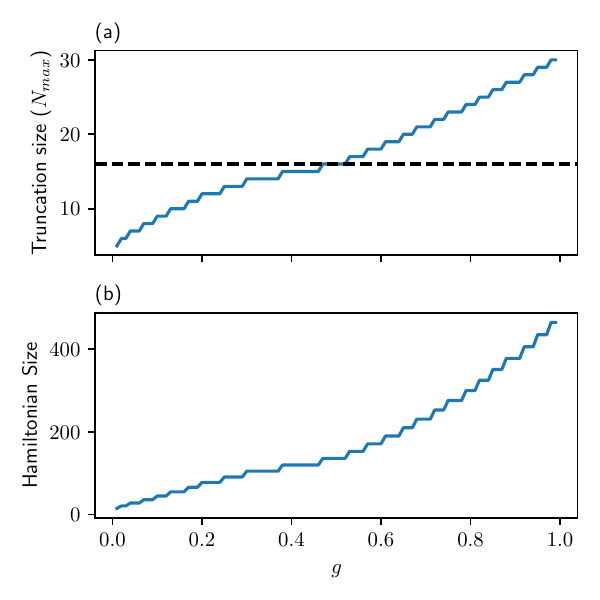}
\caption{Panel (a) shows the maximum eigenvalue deviation at each value of $g$, following
the adiabatic path shown as the yellow line in the middle panel of 
Fig.~\ref{fig:ac-continuation-sweep-2D-efficiencies} in the main text. The black dashed
line shows the truncation we used throughout the perturbative sections of the paper. 
Panel (b) shows the size of the truncated Hilbert space. }
\label{fig:ac-sweep-convergence}
\end{figure}

Bosonic modes are represented in QDESH using the Fock basis, and as such must be
truncated at some finite order. Throughout the main body of the paper, we use a
standard truncation scheme, which is to truncate by total quantum number.  In a 
single-spin and multimode system, the wavefunctions are represented as
\begin{equation}
    \ket{\psi} = \ket{s_0,n_0,n_1,...}
\end{equation}
and the total number operator is
\begin{equation}
    N=\sum_j a^\dagger _j a_j
\end{equation}
we truncate such that $\bra\psi N\ket{\psi} <N_{max}$. This is the truncation scheme 
implemented in QuTiP as the excitation-number restricted (ENR) basis.  For the 
perturbative regime of the paper, we generally used $N_{max}=16$ for the PT 
calculations.  To validate those calculations, we typically performed a full
diagonalization of the Hamiltonian using a more traditional box-style 
truncation with 18 basis terms in each mode, so as to test both the PT calculations,
and the truncation. By our convergence
studies, we determined that this was more than enough to achieve convergence of the
eigenvalues at the $10^{-6}$ level.  For our work in the deepstrong coupling regime,
we pushed the truncation out to $N_{max}=40$, which was sufficient to provide 
convergence at $10^{-6}$, as compared with a calculation done with $N_{max}=80$.  
We show the convergence of the targeted eigenvalues as a function of the coupling
strength $g$ in Fig.~\ref{fig:ac-sweep-convergence}.

\begin{figure}
\includegraphics[width=1\columnwidth]{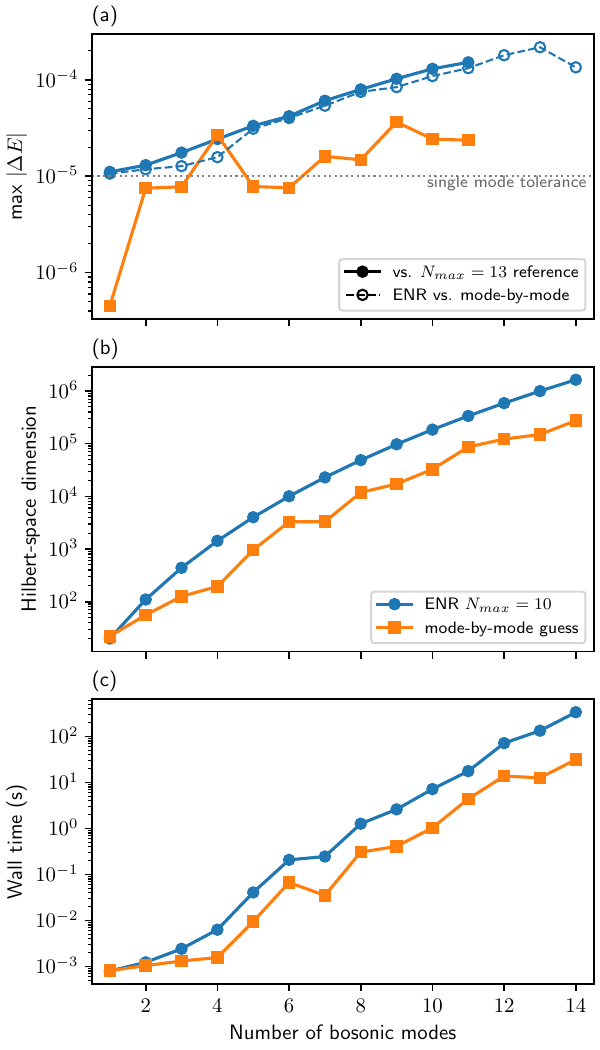}
\caption{Panel (a) shows the maximum absolute error over
all eigenvalues, as compared with $N_{max}=13$, up to
11 modes. We also compared against $N_{max}=20$ up to 7
modes, and the results were visually identical on this
plot's scale. Beyond 11 modes, we only compared the 
per-mode inspired guess with the $N_{max}=10$ ENR 
truncation. Based upon the trend, we conclude that both
$N_{max}=10$ ENR and our guess continue to be converged
to about $2\times10^{-4}$ or better.  Panel (b) shows
a comparison of the size of the Hilbert space for each
truncation strategy. The reduced size of the Hilbert
space leads naturally to faster calculations. And panel
(c) shows the improvements in wall clock time for 40th-order
perturbation theory using QDESH.}
\label{fig:truncation-comparison}
\end{figure}

The ENR basis is a useful basis for multi-mode calculations. However, it is not 
necessarily the best basis choice.  We have implemented a more flexible basis truncation,
along with a simple way of guessing what the best choice is. That simple guess can then
be used to find a nearly-optimal basis truncation strategy.  Our basis truncation is
an $L^p$ simplex with unequal sides. We keep basis elements based upon the criterion
\begin{equation}
    \left(\sum_j w_j n_j^p\right)^{1/p}<N_{max}
\end{equation}
where each mode can have its own weight $w_j$. When $p=1$ and $w_j=1$, this is the 
ENR basis.  Although this truncation strategy is much more flexible, it also represents
a huge parameter space to search for good truncations.  We have found that a very good
starting guess is to determine the best $n_{j,max}$ for each mode by running a quick
convergence test on the system with the spin coupled to only that mode.  We then find
the weights to be $w_j=\left(\max_k n_{k,max}/n_{j,max}\right)^p$. Thus the mode 
with the largest truncation size gets a weight of 1, and the rest get weights $\geq1$. We
then apply the guess 
\begin{equation}
    \left(\sum_j w_j n_j^{p}\right)^{1/p}<N
\end{equation}
and vary $N$ and $p$ until we satisfy our desired tolerance. We find that $p=1,1.25,1.5,1.75,2$
are a useful set to check.  We have also found that if one does not want to search the space,
that $N=\max{n_{j,max}}$ and $p=1.5$ is often a good choice whenever couplings are small enough
that the perturbative series can be re-summed.  Beyond that point, $N$ must be made larger,
and $p=2$ may be better.  We stress that this strategy does not find the true optimal truncated
basis. But we find that it does in general perform better than the ENR basis.  As an example, 
we show timings and convergence behaviour of the models used to test timing in 
Fig.~\ref{fig:truncation-comparison}. In this case we used the guess $N=\max{n_{j,max}}$ and $p=1.5$
directly without further search. We set the per-mode convergence tolerance to $1e-5$. This resulted
in truncated bases that were both smaller than ENR, and also better converged.  Note that we have found
that the initial guess $N=\max{n_{j,max}}$ and $p=1.5$ typically gets within about a factor of 5 of
the per-mode tolerance (though not in the deepstrong coupling regime).  Rather than searching for
the optimal truncation, we simply compared the eigenvalues to reference eigenvalues with a model 
using ENR truncation and $N_{max}=20$ where feasible, and then $N_{max}=13$ once the number of modes
became too large. The $N_{max}=20$ and $N_{max}=13$ references gave the same maximum deviation for
all models where we used both, which gives confidence in the $N_{max}=13$ case. For the largest
system sizes, we only compared our guess with ENR of $N_{max}=10$.

\end{appendix}

\section*{AI Use Disclosure}
The authors used Anthropic's Claude to assist in the creation of the Python package QDESH.
Most of the core functionality was first written by the authors, and then was improved 
and extended by Claude, although some parts were written exclusively by Claude. 
For more on this see the section "On the use of Artificial Intelligence" in the QDESH README. 
All of the scientific ideas and 
conclusions in this paper are the authors' own. The authors wrote most of the paper themselves.
Claude was used for literature search and review, and in some cases for help
in framing comparisons to other methods and papers, as well as in describing the
preconditioner used for the interior eigensolvers. When Claude was used to generate text,
most of that text was edited by the authors to put it into their own words. Some phrasing
through the paper, and some sentences in appendices remain in Claude's words. Claude was 
also used to generate and run benchmarking scripts, particularly for the development of
the interior eigensolvers. Claude was also used to check the manuscript for errors.

\section*{Data Availability}
The code that generates the data for each figure in this paper is available on GitHub at
\hyperlink{https://github.com/peterarose/qdesh}{https://github.com/peterarose/qdesh}. The
code itself is also available through the Python Package Index (PyPI) via pip install qdesh.
All of the data that is seen in the figures in this paper, along with python scripts that
plot each figure, are available through Zenodo at \hyperlink{https://doi.org/10.5281/zenodo.25501699}{https://doi.org/10.5281/zenodo.25501699}.

\section*{Acknowledgements}
Peter A Rose would like to thank Professor Lora Ramunno and Professor Jacob J. Krich
for helpful conversations.

\bibliographystyle{apsrev4-2}
\bibliography{OpenRabiModel}

\begin{thebibliography}{65}%
\makeatletter
\providecommand \@ifxundefined [1]{%
 \@ifx{#1\undefined}
}%
\providecommand \@ifnum [1]{%
 \ifnum #1\expandafter \@firstoftwo
 \else \expandafter \@secondoftwo
 \fi
}%
\providecommand \@ifx [1]{%
 \ifx #1\expandafter \@firstoftwo
 \else \expandafter \@secondoftwo
 \fi
}%
\providecommand \natexlab [1]{#1}%
\providecommand \enquote  [1]{``#1''}%
\providecommand \bibnamefont  [1]{#1}%
\providecommand \bibfnamefont [1]{#1}%
\providecommand \citenamefont [1]{#1}%
\providecommand \href@noop [0]{\@secondoftwo}%
\providecommand \href [0]{\begingroup \@sanitize@url \@href}%
\providecommand \@href[1]{\@@startlink{#1}\@@href}%
\providecommand \@@href[1]{\endgroup#1\@@endlink}%
\providecommand \@sanitize@url [0]{\catcode `\\12\catcode `\$12\catcode
  `\&12\catcode `\#12\catcode `\^12\catcode `\_12\catcode `\%12\relax}%
\providecommand \@@startlink[1]{}%
\providecommand \@@endlink[0]{}%
\providecommand \url  [0]{\begingroup\@sanitize@url \@url }%
\providecommand \@url [1]{\endgroup\@href {#1}{\urlprefix }}%
\providecommand \urlprefix  [0]{URL }%
\providecommand \Eprint [0]{\href }%
\providecommand \doibase [0]{https://doi.org/}%
\providecommand \selectlanguage [0]{\@gobble}%
\providecommand \bibinfo  [0]{\@secondoftwo}%
\providecommand \bibfield  [0]{\@secondoftwo}%
\providecommand \translation [1]{[#1]}%
\providecommand \BibitemOpen [0]{}%
\providecommand \bibitemStop [0]{}%
\providecommand \bibitemNoStop [0]{.\EOS\space}%
\providecommand \EOS [0]{\spacefactor3000\relax}%
\providecommand \BibitemShut  [1]{\csname bibitem#1\endcsname}%
\let\auto@bib@innerbib\@empty
\bibitem [{\citenamefont {{Forn-D{\'i}az}}(2019)}]{forndiaz2019}%
  \BibitemOpen
  \bibfield  {author} {\bibinfo {author} {\bibfnamefont {P.}~\bibnamefont
  {{Forn-D{\'i}az}}},\ }\bibfield  {journal} {\bibinfo  {journal} {Reviews of
  Modern Physics}\ }\textbf {\bibinfo {volume} {91}},\ \href
  {https://doi.org/10.1103/RevModPhys.91.025005} {10.1103/RevModPhys.91.025005}
  (\bibinfo {year} {2019})\BibitemShut {NoStop}%
\bibitem [{\citenamefont {Frisk~Kockum}\ \emph {et~al.}(2019)\citenamefont
  {Frisk~Kockum}, \citenamefont {Miranowicz}, \citenamefont {De~Liberato},
  \citenamefont {Savasta},\ and\ \citenamefont {Nori}}]{friskkockum2019}%
  \BibitemOpen
  \bibfield  {author} {\bibinfo {author} {\bibfnamefont {A.}~\bibnamefont
  {Frisk~Kockum}}, \bibinfo {author} {\bibfnamefont {A.}~\bibnamefont
  {Miranowicz}}, \bibinfo {author} {\bibfnamefont {S.}~\bibnamefont
  {De~Liberato}}, \bibinfo {author} {\bibfnamefont {S.}~\bibnamefont
  {Savasta}},\ and\ \bibinfo {author} {\bibfnamefont {F.}~\bibnamefont
  {Nori}},\ }\href {https://doi.org/10.1038/s42254-018-0006-2} {\bibfield
  {journal} {\bibinfo  {journal} {Nature Reviews Physics}\ }\textbf {\bibinfo
  {volume} {1}},\ \bibinfo {pages} {19} (\bibinfo {year} {2019})}\BibitemShut
  {NoStop}%
\bibitem [{\citenamefont {Rabi}(1936)}]{rabi1936}%
  \BibitemOpen
  \bibfield  {author} {\bibinfo {author} {\bibfnamefont {I.~I.}\ \bibnamefont
  {Rabi}},\ }\href {https://doi.org/10.1103/PhysRev.49.324} {\bibfield
  {journal} {\bibinfo  {journal} {Physical Review}\ }\textbf {\bibinfo {volume}
  {49}},\ \bibinfo {pages} {324} (\bibinfo {year} {1936})}\BibitemShut
  {NoStop}%
\bibitem [{\citenamefont {Rabi}(1937)}]{rabi1937}%
  \BibitemOpen
  \bibfield  {author} {\bibinfo {author} {\bibfnamefont {I.~I.}\ \bibnamefont
  {Rabi}},\ }\href {https://doi.org/10.1103/PhysRev.51.652} {\bibfield
  {journal} {\bibinfo  {journal} {Physical Review}\ }\textbf {\bibinfo {volume}
  {51}},\ \bibinfo {pages} {652} (\bibinfo {year} {1937})}\BibitemShut
  {NoStop}%
\bibitem [{\citenamefont {Braak}(2011)}]{braak2011}%
  \BibitemOpen
  \bibfield  {author} {\bibinfo {author} {\bibfnamefont {D.}~\bibnamefont
  {Braak}},\ }\href {https://doi.org/10.1103/PhysRevLett.107.100401} {\bibfield
   {journal} {\bibinfo  {journal} {Physical Review Letters}\ }\textbf {\bibinfo
  {volume} {107}},\ \bibinfo {pages} {100401} (\bibinfo {year}
  {2011})}\BibitemShut {NoStop}%
\bibitem [{\citenamefont {Kockum}\ \emph
  {et~al.}(2017{\natexlab{a}})\citenamefont {Kockum}, \citenamefont
  {Miranowicz}, \citenamefont {Macr{\`i}}, \citenamefont {Savasta},\ and\
  \citenamefont {Nori}}]{kockum2017a}%
  \BibitemOpen
  \bibfield  {author} {\bibinfo {author} {\bibfnamefont {A.~F.}\ \bibnamefont
  {Kockum}}, \bibinfo {author} {\bibfnamefont {A.}~\bibnamefont {Miranowicz}},
  \bibinfo {author} {\bibfnamefont {V.}~\bibnamefont {Macr{\`i}}}, \bibinfo
  {author} {\bibfnamefont {S.}~\bibnamefont {Savasta}},\ and\ \bibinfo {author}
  {\bibfnamefont {F.}~\bibnamefont {Nori}},\ }\href
  {https://doi.org/10.1103/PhysRevA.95.063849} {\bibfield  {journal} {\bibinfo
  {journal} {Physical Review A}\ }\textbf {\bibinfo {volume} {95}},\ \bibinfo
  {pages} {063849} (\bibinfo {year} {2017}{\natexlab{a}})}\BibitemShut
  {NoStop}%
\bibitem [{\citenamefont {Garziano}\ \emph {et~al.}(2015)\citenamefont
  {Garziano}, \citenamefont {Stassi}, \citenamefont {Macr{\`i}}, \citenamefont
  {Kockum}, \citenamefont {Savasta},\ and\ \citenamefont
  {Nori}}]{garziano2015}%
  \BibitemOpen
  \bibfield  {author} {\bibinfo {author} {\bibfnamefont {L.}~\bibnamefont
  {Garziano}}, \bibinfo {author} {\bibfnamefont {R.}~\bibnamefont {Stassi}},
  \bibinfo {author} {\bibfnamefont {V.}~\bibnamefont {Macr{\`i}}}, \bibinfo
  {author} {\bibfnamefont {A.~F.}\ \bibnamefont {Kockum}}, \bibinfo {author}
  {\bibfnamefont {S.}~\bibnamefont {Savasta}},\ and\ \bibinfo {author}
  {\bibfnamefont {F.}~\bibnamefont {Nori}},\ }\href
  {https://doi.org/10.1103/PhysRevA.92.063830} {\bibfield  {journal} {\bibinfo
  {journal} {Physical Review A}\ }\textbf {\bibinfo {volume} {92}},\ \bibinfo
  {pages} {063830} (\bibinfo {year} {2015})}\BibitemShut {NoStop}%
\bibitem [{\citenamefont {Ma}\ and\ \citenamefont {Law}(2015)}]{ma2015}%
  \BibitemOpen
  \bibfield  {author} {\bibinfo {author} {\bibfnamefont {K.~K.~W.}\
  \bibnamefont {Ma}}\ and\ \bibinfo {author} {\bibfnamefont {C.~K.}\
  \bibnamefont {Law}},\ }\href {https://doi.org/10.1103/PhysRevA.92.023842}
  {\bibfield  {journal} {\bibinfo  {journal} {Physical Review A}\ }\textbf
  {\bibinfo {volume} {92}},\ \bibinfo {pages} {023842} (\bibinfo {year}
  {2015})}\BibitemShut {NoStop}%
\bibitem [{\citenamefont {Chilingaryan}\ and\ \citenamefont
  {{Rodr{\'i}guez-Lara}}(2015)}]{chilingaryan2015}%
  \BibitemOpen
  \bibfield  {author} {\bibinfo {author} {\bibfnamefont {S.~A.}\ \bibnamefont
  {Chilingaryan}}\ and\ \bibinfo {author} {\bibfnamefont {B.~M.}\ \bibnamefont
  {{Rodr{\'i}guez-Lara}}},\ }\href
  {https://doi.org/10.1088/0953-4075/48/24/245501} {\bibfield  {journal}
  {\bibinfo  {journal} {Journal of Physics B: Atomic, Molecular and Optical
  Physics}\ }\textbf {\bibinfo {volume} {48}},\ \bibinfo {pages} {245501}
  (\bibinfo {year} {2015})}\BibitemShut {NoStop}%
\bibitem [{\citenamefont {Cheng}\ \emph {et~al.}(2025)\citenamefont {Cheng},
  \citenamefont {Lan}, \citenamefont {Ye},\ and\ \citenamefont
  {Zhong}}]{cheng2025}%
  \BibitemOpen
  \bibfield  {author} {\bibinfo {author} {\bibfnamefont {L.-Y.}\ \bibnamefont
  {Cheng}}, \bibinfo {author} {\bibfnamefont {Z.-L.}\ \bibnamefont {Lan}},
  \bibinfo {author} {\bibfnamefont {S.-Y.}\ \bibnamefont {Ye}},\ and\ \bibinfo
  {author} {\bibfnamefont {Z.-R.}\ \bibnamefont {Zhong}},\ }\href
  {https://doi.org/10.1088/1612-202X/addd85} {\bibfield  {journal} {\bibinfo
  {journal} {Laser Physics Letters}\ }\textbf {\bibinfo {volume} {22}},\
  \bibinfo {pages} {065206} (\bibinfo {year} {2025})}\BibitemShut {NoStop}%
\bibitem [{\citenamefont {Kockum}\ \emph
  {et~al.}(2017{\natexlab{b}})\citenamefont {Kockum}, \citenamefont
  {Macr{\`i}}, \citenamefont {Garziano}, \citenamefont {Savasta},\ and\
  \citenamefont {Nori}}]{kockum2017}%
  \BibitemOpen
  \bibfield  {author} {\bibinfo {author} {\bibfnamefont {A.~F.}\ \bibnamefont
  {Kockum}}, \bibinfo {author} {\bibfnamefont {V.}~\bibnamefont {Macr{\`i}}},
  \bibinfo {author} {\bibfnamefont {L.}~\bibnamefont {Garziano}}, \bibinfo
  {author} {\bibfnamefont {S.}~\bibnamefont {Savasta}},\ and\ \bibinfo {author}
  {\bibfnamefont {F.}~\bibnamefont {Nori}},\ }\href
  {https://doi.org/10.1038/s41598-017-04225-3} {\bibfield  {journal} {\bibinfo
  {journal} {Scientific Reports}\ }\textbf {\bibinfo {volume} {7}},\ \bibinfo
  {pages} {5313} (\bibinfo {year} {2017}{\natexlab{b}})}\BibitemShut {NoStop}%
\bibitem [{\citenamefont {Koshino}\ \emph {et~al.}(2022)\citenamefont
  {Koshino}, \citenamefont {Shitara}, \citenamefont {Ao},\ and\ \citenamefont
  {Semba}}]{koshino2022}%
  \BibitemOpen
  \bibfield  {author} {\bibinfo {author} {\bibfnamefont {K.}~\bibnamefont
  {Koshino}}, \bibinfo {author} {\bibfnamefont {T.}~\bibnamefont {Shitara}},
  \bibinfo {author} {\bibfnamefont {Z.}~\bibnamefont {Ao}},\ and\ \bibinfo
  {author} {\bibfnamefont {K.}~\bibnamefont {Semba}},\ }\href
  {https://doi.org/10.1103/PhysRevResearch.4.013013} {\bibfield  {journal}
  {\bibinfo  {journal} {Physical Review Research}\ }\textbf {\bibinfo {volume}
  {4}},\ \bibinfo {pages} {013013} (\bibinfo {year} {2022})}\BibitemShut
  {NoStop}%
\bibitem [{\citenamefont {Garziano}\ \emph {et~al.}(2016)\citenamefont
  {Garziano}, \citenamefont {Macr{\`i}}, \citenamefont {Stassi}, \citenamefont
  {Di~Stefano}, \citenamefont {Nori},\ and\ \citenamefont
  {Savasta}}]{garziano2016}%
  \BibitemOpen
  \bibfield  {author} {\bibinfo {author} {\bibfnamefont {L.}~\bibnamefont
  {Garziano}}, \bibinfo {author} {\bibfnamefont {V.}~\bibnamefont {Macr{\`i}}},
  \bibinfo {author} {\bibfnamefont {R.}~\bibnamefont {Stassi}}, \bibinfo
  {author} {\bibfnamefont {O.}~\bibnamefont {Di~Stefano}}, \bibinfo {author}
  {\bibfnamefont {F.}~\bibnamefont {Nori}},\ and\ \bibinfo {author}
  {\bibfnamefont {S.}~\bibnamefont {Savasta}},\ }\href
  {https://doi.org/10.1103/PhysRevLett.117.043601} {\bibfield  {journal}
  {\bibinfo  {journal} {Physical Review Letters}\ }\textbf {\bibinfo {volume}
  {117}},\ \bibinfo {pages} {043601} (\bibinfo {year} {2016})}\BibitemShut
  {NoStop}%
\bibitem [{\citenamefont {Stassi}\ \emph {et~al.}(2017)\citenamefont {Stassi},
  \citenamefont {Macr{\`i}}, \citenamefont {Kockum}, \citenamefont
  {Di~Stefano}, \citenamefont {Miranowicz}, \citenamefont {Savasta},\ and\
  \citenamefont {Nori}}]{stassi2017}%
  \BibitemOpen
  \bibfield  {author} {\bibinfo {author} {\bibfnamefont {R.}~\bibnamefont
  {Stassi}}, \bibinfo {author} {\bibfnamefont {V.}~\bibnamefont {Macr{\`i}}},
  \bibinfo {author} {\bibfnamefont {A.~F.}\ \bibnamefont {Kockum}}, \bibinfo
  {author} {\bibfnamefont {O.}~\bibnamefont {Di~Stefano}}, \bibinfo {author}
  {\bibfnamefont {A.}~\bibnamefont {Miranowicz}}, \bibinfo {author}
  {\bibfnamefont {S.}~\bibnamefont {Savasta}},\ and\ \bibinfo {author}
  {\bibfnamefont {F.}~\bibnamefont {Nori}},\ }\href
  {https://doi.org/10.1103/PhysRevA.96.023818} {\bibfield  {journal} {\bibinfo
  {journal} {Physical Review A}\ }\textbf {\bibinfo {volume} {96}},\ \bibinfo
  {pages} {023818} (\bibinfo {year} {2017})}\BibitemShut {NoStop}%
\bibitem [{\citenamefont {Macr{\`i}}\ \emph {et~al.}(2018)\citenamefont
  {Macr{\`i}}, \citenamefont {Nori},\ and\ \citenamefont {Kockum}}]{macri2018}%
  \BibitemOpen
  \bibfield  {author} {\bibinfo {author} {\bibfnamefont {V.}~\bibnamefont
  {Macr{\`i}}}, \bibinfo {author} {\bibfnamefont {F.}~\bibnamefont {Nori}},\
  and\ \bibinfo {author} {\bibfnamefont {A.~F.}\ \bibnamefont {Kockum}},\
  }\href {https://doi.org/10.1103/PhysRevA.98.062327} {\bibfield  {journal}
  {\bibinfo  {journal} {Physical Review A}\ }\textbf {\bibinfo {volume} {98}},\
  \bibinfo {pages} {062327} (\bibinfo {year} {2018})}\BibitemShut {NoStop}%
\bibitem [{\citenamefont {Wang}\ \emph {et~al.}(2025)\citenamefont {Wang},
  \citenamefont {Mercurio}, \citenamefont {Ridolfo}, \citenamefont {Wang},
  \citenamefont {Chen}, \citenamefont {Wang}, \citenamefont {Liu},
  \citenamefont {Sun}, \citenamefont {Li}, \citenamefont {Nori}, \citenamefont
  {Savasta},\ and\ \citenamefont {You}}]{wang2025}%
  \BibitemOpen
  \bibfield  {author} {\bibinfo {author} {\bibfnamefont {S.-P.}\ \bibnamefont
  {Wang}}, \bibinfo {author} {\bibfnamefont {A.}~\bibnamefont {Mercurio}},
  \bibinfo {author} {\bibfnamefont {A.}~\bibnamefont {Ridolfo}}, \bibinfo
  {author} {\bibfnamefont {Y.}~\bibnamefont {Wang}}, \bibinfo {author}
  {\bibfnamefont {M.}~\bibnamefont {Chen}}, \bibinfo {author} {\bibfnamefont
  {W.}~\bibnamefont {Wang}}, \bibinfo {author} {\bibfnamefont {Y.}~\bibnamefont
  {Liu}}, \bibinfo {author} {\bibfnamefont {H.}~\bibnamefont {Sun}}, \bibinfo
  {author} {\bibfnamefont {T.}~\bibnamefont {Li}}, \bibinfo {author}
  {\bibfnamefont {F.}~\bibnamefont {Nori}}, \bibinfo {author} {\bibfnamefont
  {S.}~\bibnamefont {Savasta}},\ and\ \bibinfo {author} {\bibfnamefont {J.~Q.}\
  \bibnamefont {You}},\ }\href {https://doi.org/10.1038/s41467-025-63783-7}
  {\bibfield  {journal} {\bibinfo  {journal} {Nature Communications}\ }\textbf
  {\bibinfo {volume} {16}},\ \bibinfo {pages} {8730} (\bibinfo {year}
  {2025})}\BibitemShut {NoStop}%
\bibitem [{\citenamefont {Hirschfelder}(1978)}]{hirschfelder1978}%
  \BibitemOpen
  \bibfield  {author} {\bibinfo {author} {\bibfnamefont {J.~O.}\ \bibnamefont
  {Hirschfelder}},\ }\href {https://doi.org/10.1016/0009-2614(78)85650-4}
  {\bibfield  {journal} {\bibinfo  {journal} {Chemical Physics Letters}\
  }\textbf {\bibinfo {volume} {54}},\ \bibinfo {pages} {1} (\bibinfo {year}
  {1978})}\BibitemShut {NoStop}%
\bibitem [{\citenamefont {Van~Vleck}(1929)}]{vanvleck1929}%
  \BibitemOpen
  \bibfield  {author} {\bibinfo {author} {\bibfnamefont {J.~H.}\ \bibnamefont
  {Van~Vleck}},\ }\href {https://doi.org/10.1103/PhysRev.33.467} {\bibfield
  {journal} {\bibinfo  {journal} {Physical Review}\ }\textbf {\bibinfo {volume}
  {33}},\ \bibinfo {pages} {467} (\bibinfo {year} {1929})}\BibitemShut
  {NoStop}%
\bibitem [{\citenamefont {L{\"o}wdin}(1951)}]{lowdin1951}%
  \BibitemOpen
  \bibfield  {author} {\bibinfo {author} {\bibfnamefont {P.-O.}\ \bibnamefont
  {L{\"o}wdin}},\ }\href {https://doi.org/10.1063/1.1748067} {\bibfield
  {journal} {\bibinfo  {journal} {The Journal of Chemical Physics}\ }\textbf
  {\bibinfo {volume} {19}},\ \bibinfo {pages} {1396} (\bibinfo {year}
  {1951})}\BibitemShut {NoStop}%
\bibitem [{\citenamefont {Kirtman}(1968)}]{kirtman1968}%
  \BibitemOpen
  \bibfield  {author} {\bibinfo {author} {\bibfnamefont {B.}~\bibnamefont
  {Kirtman}},\ }\href {https://doi.org/10.1063/1.1670695} {\bibfield  {journal}
  {\bibinfo  {journal} {The Journal of Chemical Physics}\ }\textbf {\bibinfo
  {volume} {49}},\ \bibinfo {pages} {3890} (\bibinfo {year}
  {1968})}\BibitemShut {NoStop}%
\bibitem [{\citenamefont {Certain}\ and\ \citenamefont
  {Hirschfelder}(1970)}]{certain1970}%
  \BibitemOpen
  \bibfield  {author} {\bibinfo {author} {\bibfnamefont {P.~R.}\ \bibnamefont
  {Certain}}\ and\ \bibinfo {author} {\bibfnamefont {J.~O.}\ \bibnamefont
  {Hirschfelder}},\ }\href {https://doi.org/10.1063/1.1672896} {\bibfield
  {journal} {\bibinfo  {journal} {The Journal of Chemical Physics}\ }\textbf
  {\bibinfo {volume} {52}},\ \bibinfo {pages} {5977} (\bibinfo {year}
  {1970})}\BibitemShut {NoStop}%
\bibitem [{\citenamefont {Shavitt}\ and\ \citenamefont
  {Redmon}(1980)}]{shavitt1980}%
  \BibitemOpen
  \bibfield  {author} {\bibinfo {author} {\bibfnamefont {I.}~\bibnamefont
  {Shavitt}}\ and\ \bibinfo {author} {\bibfnamefont {L.~T.}\ \bibnamefont
  {Redmon}},\ }\href {https://doi.org/10.1063/1.440050} {\bibfield  {journal}
  {\bibinfo  {journal} {The Journal of Chemical Physics}\ }\textbf {\bibinfo
  {volume} {73}},\ \bibinfo {pages} {5711} (\bibinfo {year}
  {1980})}\BibitemShut {NoStop}%
\bibitem [{\citenamefont {Roth}\ and\ \citenamefont
  {Langhammer}(2010)}]{roth2010}%
  \BibitemOpen
  \bibfield  {author} {\bibinfo {author} {\bibfnamefont {R.}~\bibnamefont
  {Roth}}\ and\ \bibinfo {author} {\bibfnamefont {J.}~\bibnamefont
  {Langhammer}},\ }\href {https://doi.org/10.1016/j.physletb.2009.12.046}
  {\bibfield  {journal} {\bibinfo  {journal} {Physics Letters B}\ }\textbf
  {\bibinfo {volume} {683}},\ \bibinfo {pages} {272} (\bibinfo {year}
  {2010})}\BibitemShut {NoStop}%
\bibitem [{\citenamefont {Langhammer}\ \emph {et~al.}(2012)\citenamefont
  {Langhammer}, \citenamefont {Roth},\ and\ \citenamefont
  {Stumpf}}]{langhammer2012}%
  \BibitemOpen
  \bibfield  {author} {\bibinfo {author} {\bibfnamefont {J.}~\bibnamefont
  {Langhammer}}, \bibinfo {author} {\bibfnamefont {R.}~\bibnamefont {Roth}},\
  and\ \bibinfo {author} {\bibfnamefont {C.}~\bibnamefont {Stumpf}},\ }\href
  {https://doi.org/10.1103/PhysRevC.86.054315} {\bibfield  {journal} {\bibinfo
  {journal} {Physical Review C}\ }\textbf {\bibinfo {volume} {86}},\ \bibinfo
  {pages} {054315} (\bibinfo {year} {2012})}\BibitemShut {NoStop}%
\bibitem [{\citenamefont {Casanova}\ \emph {et~al.}(2010)\citenamefont
  {Casanova}, \citenamefont {Romero}, \citenamefont {Lizuain}, \citenamefont
  {{Garc{\'i}a-Ripoll}},\ and\ \citenamefont {Solano}}]{casanova2010}%
  \BibitemOpen
  \bibfield  {author} {\bibinfo {author} {\bibfnamefont {J.}~\bibnamefont
  {Casanova}}, \bibinfo {author} {\bibfnamefont {G.}~\bibnamefont {Romero}},
  \bibinfo {author} {\bibfnamefont {I.}~\bibnamefont {Lizuain}}, \bibinfo
  {author} {\bibfnamefont {J.~J.}\ \bibnamefont {{Garc{\'i}a-Ripoll}}},\ and\
  \bibinfo {author} {\bibfnamefont {E.}~\bibnamefont {Solano}},\ }\href
  {https://doi.org/10.1103/PhysRevLett.105.263603} {\bibfield  {journal}
  {\bibinfo  {journal} {Physical Review Letters}\ }\textbf {\bibinfo {volume}
  {105}},\ \bibinfo {pages} {263603} (\bibinfo {year} {2010})}\BibitemShut
  {NoStop}%
\bibitem [{\citenamefont {Araya~Day}\ \emph {et~al.}(2025)\citenamefont
  {Araya~Day}, \citenamefont {Miles}, \citenamefont {Kerstens}, \citenamefont
  {Varjas},\ and\ \citenamefont {Akhmerov}}]{arayaday2025}%
  \BibitemOpen
  \bibfield  {author} {\bibinfo {author} {\bibfnamefont {I.}~\bibnamefont
  {Araya~Day}}, \bibinfo {author} {\bibfnamefont {S.}~\bibnamefont {Miles}},
  \bibinfo {author} {\bibfnamefont {H.}~\bibnamefont {Kerstens}}, \bibinfo
  {author} {\bibfnamefont {D.}~\bibnamefont {Varjas}},\ and\ \bibinfo {author}
  {\bibfnamefont {A.~R.}\ \bibnamefont {Akhmerov}},\ }\href
  {https://doi.org/10.21468/SciPostPhysCodeb.50} {\bibfield  {journal}
  {\bibinfo  {journal} {SciPost Physics Codebases}\ ,\ \bibinfo {pages} {050}}
  (\bibinfo {year} {2025})}\BibitemShut {NoStop}%
\bibitem [{\citenamefont {Diotallevi}\ \emph {et~al.}(2024)\citenamefont
  {Diotallevi}, \citenamefont {Reascos},\ and\ \citenamefont
  {Benito}}]{diotallevi2024}%
  \BibitemOpen
  \bibfield  {author} {\bibinfo {author} {\bibfnamefont {G.~F.}\ \bibnamefont
  {Diotallevi}}, \bibinfo {author} {\bibfnamefont {L.}~\bibnamefont
  {Reascos}},\ and\ \bibinfo {author} {\bibfnamefont {M.}~\bibnamefont
  {Benito}},\ }\href {https://doi.org/10.48550/arXiv.2412.10240} {\bibinfo
  {title} {{{SymPT}}: A comprehensive tool for automating effective
  {{Hamiltonian}} derivations}} (\bibinfo {year} {2024}),\ \Eprint
  {https://arxiv.org/abs/2412.10240} {arXiv:2412.10240 [quant-ph]} \BibitemShut
  {NoStop}%
\bibitem [{\citenamefont {Li}\ \emph {et~al.}(2022)\citenamefont {Li},
  \citenamefont {Calarco},\ and\ \citenamefont {Motzoi}}]{li2022}%
  \BibitemOpen
  \bibfield  {author} {\bibinfo {author} {\bibfnamefont {B.}~\bibnamefont
  {Li}}, \bibinfo {author} {\bibfnamefont {T.}~\bibnamefont {Calarco}},\ and\
  \bibinfo {author} {\bibfnamefont {F.}~\bibnamefont {Motzoi}},\ }\href
  {https://doi.org/10.1103/PRXQuantum.3.030313} {\bibfield  {journal} {\bibinfo
   {journal} {PRX Quantum}\ }\textbf {\bibinfo {volume} {3}},\ \bibinfo {pages}
  {030313} (\bibinfo {year} {2022})}\BibitemShut {NoStop}%
\bibitem [{\citenamefont {James}\ and\ \citenamefont
  {Jerke}(2007)}]{james2007}%
  \BibitemOpen
  \bibfield  {author} {\bibinfo {author} {\bibfnamefont {D.~F.}\ \bibnamefont
  {James}}\ and\ \bibinfo {author} {\bibfnamefont {J.}~\bibnamefont {Jerke}},\
  }\href {https://doi.org/10.1139/p07-060} {\bibfield  {journal} {\bibinfo
  {journal} {Canadian Journal of Physics}\ }\textbf {\bibinfo {volume} {85}},\
  \bibinfo {pages} {625} (\bibinfo {year} {2007})}\BibitemShut {NoStop}%
\bibitem [{\citenamefont {Gamel}\ and\ \citenamefont
  {James}(2010)}]{gamel2010}%
  \BibitemOpen
  \bibfield  {author} {\bibinfo {author} {\bibfnamefont {O.}~\bibnamefont
  {Gamel}}\ and\ \bibinfo {author} {\bibfnamefont {D.~F.~V.}\ \bibnamefont
  {James}},\ }\href {https://doi.org/10.1103/PhysRevA.82.052106} {\bibfield
  {journal} {\bibinfo  {journal} {Physical Review A}\ }\textbf {\bibinfo
  {volume} {82}},\ \bibinfo {pages} {052106} (\bibinfo {year}
  {2010})}\BibitemShut {NoStop}%
\bibitem [{\citenamefont {Shao}\ \emph {et~al.}(2017)\citenamefont {Shao},
  \citenamefont {Wu},\ and\ \citenamefont {Feng}}]{shao2017}%
  \BibitemOpen
  \bibfield  {author} {\bibinfo {author} {\bibfnamefont {W.}~\bibnamefont
  {Shao}}, \bibinfo {author} {\bibfnamefont {C.}~\bibnamefont {Wu}},\ and\
  \bibinfo {author} {\bibfnamefont {X.-L.}\ \bibnamefont {Feng}},\ }\href
  {https://doi.org/10.1103/PhysRevA.95.032124} {\bibfield  {journal} {\bibinfo
  {journal} {Physical Review A}\ }\textbf {\bibinfo {volume} {95}},\ \bibinfo
  {pages} {032124} (\bibinfo {year} {2017})}\BibitemShut {NoStop}%
\bibitem [{\citenamefont {Rosado}\ and\ \citenamefont
  {Arraut}(2023)}]{rosado2023}%
  \BibitemOpen
  \bibfield  {author} {\bibinfo {author} {\bibfnamefont {W.}~\bibnamefont
  {Rosado}}\ and\ \bibinfo {author} {\bibfnamefont {I.}~\bibnamefont
  {Arraut}},\ }\href {https://doi.org/10.1103/PhysRevA.108.066201} {\bibfield
  {journal} {\bibinfo  {journal} {Physical Review A}\ }\textbf {\bibinfo
  {volume} {108}},\ \bibinfo {pages} {066201} (\bibinfo {year}
  {2023})}\BibitemShut {NoStop}%
\bibitem [{\citenamefont {Brion}\ \emph {et~al.}(2007)\citenamefont {Brion},
  \citenamefont {Pedersen},\ and\ \citenamefont {M{\o}lmer}}]{brion2007}%
  \BibitemOpen
  \bibfield  {author} {\bibinfo {author} {\bibfnamefont {E.}~\bibnamefont
  {Brion}}, \bibinfo {author} {\bibfnamefont {L.~H.}\ \bibnamefont
  {Pedersen}},\ and\ \bibinfo {author} {\bibfnamefont {K.}~\bibnamefont
  {M{\o}lmer}},\ }\href {https://doi.org/10.1088/1751-8113/40/5/011} {\bibfield
   {journal} {\bibinfo  {journal} {Journal of Physics A: Mathematical and
  Theoretical}\ }\textbf {\bibinfo {volume} {40}},\ \bibinfo {pages} {1033}
  (\bibinfo {year} {2007})}\BibitemShut {NoStop}%
\bibitem [{\citenamefont {Paulisch}\ \emph {et~al.}(2014)\citenamefont
  {Paulisch}, \citenamefont {Rui}, \citenamefont {Ng},\ and\ \citenamefont
  {Englert}}]{paulisch2014}%
  \BibitemOpen
  \bibfield  {author} {\bibinfo {author} {\bibfnamefont {V.}~\bibnamefont
  {Paulisch}}, \bibinfo {author} {\bibfnamefont {H.}~\bibnamefont {Rui}},
  \bibinfo {author} {\bibfnamefont {H.~K.}\ \bibnamefont {Ng}},\ and\ \bibinfo
  {author} {\bibfnamefont {B.-G.}\ \bibnamefont {Englert}},\ }\href
  {https://doi.org/10.1140/epjp/i2014-14012-8} {\bibfield  {journal} {\bibinfo
  {journal} {The European Physical Journal Plus}\ }\textbf {\bibinfo {volume}
  {129}},\ \bibinfo {pages} {12} (\bibinfo {year} {2014})}\BibitemShut
  {NoStop}%
\bibitem [{\citenamefont {Maity}(2023)}]{maity2023}%
  \BibitemOpen
  \bibfield  {author} {\bibinfo {author} {\bibfnamefont {P.}~\bibnamefont
  {Maity}},\ }\href {https://doi.org/10.48550/arXiv.2301.12275} {\bibinfo
  {title} {Adiabatic elimination in the presence of multiphoton transitions in
  atoms inside a cavity}} (\bibinfo {year} {2023}),\ \Eprint
  {https://arxiv.org/abs/2301.12275} {arXiv:2301.12275 [quant-ph]} \BibitemShut
  {NoStop}%
\bibitem [{\citenamefont {Moon}\ and\ \citenamefont {Girvin}(2005)}]{moon2005}%
  \BibitemOpen
  \bibfield  {author} {\bibinfo {author} {\bibfnamefont {K.}~\bibnamefont
  {Moon}}\ and\ \bibinfo {author} {\bibfnamefont {S.~M.}\ \bibnamefont
  {Girvin}},\ }\href {https://doi.org/10.1103/PhysRevLett.95.140504} {\bibfield
   {journal} {\bibinfo  {journal} {Physical Review Letters}\ }\textbf {\bibinfo
  {volume} {95}},\ \bibinfo {pages} {140504} (\bibinfo {year}
  {2005})}\BibitemShut {NoStop}%
\bibitem [{\citenamefont {Twyeffort~Irish}(2007)}]{twyeffortirish2007}%
  \BibitemOpen
  \bibfield  {author} {\bibinfo {author} {\bibfnamefont {E.~K.}\ \bibnamefont
  {Twyeffort~Irish}},\ }\href {https://doi.org/10.1103/PhysRevLett.99.173601}
  {\bibfield  {journal} {\bibinfo  {journal} {Physical Review Letters}\
  }\textbf {\bibinfo {volume} {99}},\ \bibinfo {pages} {173601} (\bibinfo
  {year} {2007})}\BibitemShut {NoStop}%
\bibitem [{\citenamefont {Gartner}\ and\ \citenamefont
  {Moldoveanu}(2022)}]{gartner2022}%
  \BibitemOpen
  \bibfield  {author} {\bibinfo {author} {\bibfnamefont {P.}~\bibnamefont
  {Gartner}}\ and\ \bibinfo {author} {\bibfnamefont {V.}~\bibnamefont
  {Moldoveanu}},\ }\href {https://doi.org/10.1103/PhysRevA.105.023704}
  {\bibfield  {journal} {\bibinfo  {journal} {Physical Review A}\ }\textbf
  {\bibinfo {volume} {105}},\ \bibinfo {pages} {023704} (\bibinfo {year}
  {2022})}\BibitemShut {NoStop}%
\bibitem [{\citenamefont {Hausinger}\ and\ \citenamefont
  {Grifoni}(2010)}]{hausinger2010}%
  \BibitemOpen
  \bibfield  {author} {\bibinfo {author} {\bibfnamefont {J.}~\bibnamefont
  {Hausinger}}\ and\ \bibinfo {author} {\bibfnamefont {M.}~\bibnamefont
  {Grifoni}},\ }\href {https://doi.org/10.1103/PhysRevA.81.022117} {\bibfield
  {journal} {\bibinfo  {journal} {Physical Review A}\ }\textbf {\bibinfo
  {volume} {81}},\ \bibinfo {pages} {022117} (\bibinfo {year}
  {2010})}\BibitemShut {NoStop}%
\bibitem [{\citenamefont {Vierheilig}\ and\ \citenamefont
  {Grifoni}(2010)}]{vierheilig2010}%
  \BibitemOpen
  \bibfield  {author} {\bibinfo {author} {\bibfnamefont {C.}~\bibnamefont
  {Vierheilig}}\ and\ \bibinfo {author} {\bibfnamefont {M.}~\bibnamefont
  {Grifoni}},\ }\href {https://doi.org/10.1016/j.chemphys.2010.06.023}
  {\bibfield  {journal} {\bibinfo  {journal} {Chemical Physics}\ }\bibinfo
  {series} {Stochastic Processes in {{Physics}} and {{Chemistry}} (in Honor of
  {{Peter H\"anggi}})},\ \textbf {\bibinfo {volume} {375}},\ \bibinfo {pages}
  {216} (\bibinfo {year} {2010})}\BibitemShut {NoStop}%
\bibitem [{\citenamefont {Huang}\ \emph {et~al.}(2026)\citenamefont {Huang},
  \citenamefont {Luneau}, \citenamefont {Schirk}, \citenamefont {Wallner},
  \citenamefont {Schneider}, \citenamefont {Filipp}, \citenamefont {Liegener},\
  and\ \citenamefont {Rabl}}]{huang2026}%
  \BibitemOpen
  \bibfield  {author} {\bibinfo {author} {\bibfnamefont {L.}~\bibnamefont
  {Huang}}, \bibinfo {author} {\bibfnamefont {J.}~\bibnamefont {Luneau}},
  \bibinfo {author} {\bibfnamefont {J.}~\bibnamefont {Schirk}}, \bibinfo
  {author} {\bibfnamefont {F.}~\bibnamefont {Wallner}}, \bibinfo {author}
  {\bibfnamefont {C.~M.~F.}\ \bibnamefont {Schneider}}, \bibinfo {author}
  {\bibfnamefont {S.}~\bibnamefont {Filipp}}, \bibinfo {author} {\bibfnamefont
  {K.}~\bibnamefont {Liegener}},\ and\ \bibinfo {author} {\bibfnamefont
  {P.}~\bibnamefont {Rabl}},\ }\href {https://doi.org/10.1103/tnkf-ckfz}
  {\bibfield  {journal} {\bibinfo  {journal} {Physical Review A}\ }\textbf
  {\bibinfo {volume} {113}},\ \bibinfo {pages} {032620} (\bibinfo {year}
  {2026})},\ \Eprint {https://arxiv.org/abs/2509.16074} {arXiv:2509.16074
  [quant-ph]} \BibitemShut {NoStop}%
\bibitem [{\citenamefont {Lambert}\ \emph {et~al.}(2026)\citenamefont
  {Lambert}, \citenamefont {Gigu{\`e}re}, \citenamefont {Menczel},
  \citenamefont {Li}, \citenamefont {Hopf}, \citenamefont {Su{\'a}rez},
  \citenamefont {Gali}, \citenamefont {Lishman}, \citenamefont {Gadhvi},
  \citenamefont {Agarwal}, \citenamefont {Galicia}, \citenamefont {Shammah},
  \citenamefont {Nation}, \citenamefont {Johansson}, \citenamefont {Ahmed},
  \citenamefont {Cross}, \citenamefont {Pitchford},\ and\ \citenamefont
  {Nori}}]{qutip5}%
  \BibitemOpen
  \bibfield  {author} {\bibinfo {author} {\bibfnamefont {N.}~\bibnamefont
  {Lambert}}, \bibinfo {author} {\bibfnamefont {E.}~\bibnamefont
  {Gigu{\`e}re}}, \bibinfo {author} {\bibfnamefont {P.}~\bibnamefont
  {Menczel}}, \bibinfo {author} {\bibfnamefont {B.}~\bibnamefont {Li}},
  \bibinfo {author} {\bibfnamefont {P.}~\bibnamefont {Hopf}}, \bibinfo {author}
  {\bibfnamefont {G.}~\bibnamefont {Su{\'a}rez}}, \bibinfo {author}
  {\bibfnamefont {M.}~\bibnamefont {Gali}}, \bibinfo {author} {\bibfnamefont
  {J.}~\bibnamefont {Lishman}}, \bibinfo {author} {\bibfnamefont
  {R.}~\bibnamefont {Gadhvi}}, \bibinfo {author} {\bibfnamefont
  {R.}~\bibnamefont {Agarwal}}, \bibinfo {author} {\bibfnamefont
  {A.}~\bibnamefont {Galicia}}, \bibinfo {author} {\bibfnamefont
  {N.}~\bibnamefont {Shammah}}, \bibinfo {author} {\bibfnamefont
  {P.}~\bibnamefont {Nation}}, \bibinfo {author} {\bibfnamefont {J.~R.}\
  \bibnamefont {Johansson}}, \bibinfo {author} {\bibfnamefont {S.}~\bibnamefont
  {Ahmed}}, \bibinfo {author} {\bibfnamefont {S.}~\bibnamefont {Cross}},
  \bibinfo {author} {\bibfnamefont {A.}~\bibnamefont {Pitchford}},\ and\
  \bibinfo {author} {\bibfnamefont {F.}~\bibnamefont {Nori}},\ }\href
  {https://doi.org/10.1016/j.physrep.2025.10.001} {\bibfield  {journal}
  {\bibinfo  {journal} {Physics Reports}\ }\bibinfo {series} {{{QuTiP}} 5:
  {{The Quantum Toolbox}} in {{Python}}},\ \textbf {\bibinfo {volume} {1153}},\
  \bibinfo {pages} {1} (\bibinfo {year} {2026})}\BibitemShut {NoStop}%
\bibitem [{\citenamefont {Schucan}\ and\ \citenamefont
  {Weidenm{\"u}ller}(1972)}]{schucan1972}%
  \BibitemOpen
  \bibfield  {author} {\bibinfo {author} {\bibfnamefont {T.~H.}\ \bibnamefont
  {Schucan}}\ and\ \bibinfo {author} {\bibfnamefont {H.~A.}\ \bibnamefont
  {Weidenm{\"u}ller}},\ }\href {https://doi.org/10.1016/0003-4916(72)90315-6}
  {\bibfield  {journal} {\bibinfo  {journal} {Annals of Physics}\ }\textbf
  {\bibinfo {volume} {73}},\ \bibinfo {pages} {108} (\bibinfo {year}
  {1972})}\BibitemShut {NoStop}%
\bibitem [{\citenamefont {Schucan}\ and\ \citenamefont
  {Weidenm{\"u}ller}(1973)}]{schucan1973}%
  \BibitemOpen
  \bibfield  {author} {\bibinfo {author} {\bibfnamefont {T.~H.}\ \bibnamefont
  {Schucan}}\ and\ \bibinfo {author} {\bibfnamefont {H.~A.}\ \bibnamefont
  {Weidenm{\"u}ller}},\ }\href {https://doi.org/10.1016/0003-4916(73)90044-4}
  {\bibfield  {journal} {\bibinfo  {journal} {Annals of Physics}\ }\textbf
  {\bibinfo {volume} {76}},\ \bibinfo {pages} {483} (\bibinfo {year}
  {1973})}\BibitemShut {NoStop}%
\bibitem [{\citenamefont {Mercurio}\ \emph {et~al.}(2025)\citenamefont
  {Mercurio}, \citenamefont {Russo}, \citenamefont {Mauceri}, \citenamefont
  {Savasta}, \citenamefont {Nori}, \citenamefont {Macr{\`i}},\ and\
  \citenamefont {Franco}}]{mercurio2025}%
  \BibitemOpen
  \bibfield  {author} {\bibinfo {author} {\bibfnamefont {A.}~\bibnamefont
  {Mercurio}}, \bibinfo {author} {\bibfnamefont {E.}~\bibnamefont {Russo}},
  \bibinfo {author} {\bibfnamefont {F.}~\bibnamefont {Mauceri}}, \bibinfo
  {author} {\bibfnamefont {S.}~\bibnamefont {Savasta}}, \bibinfo {author}
  {\bibfnamefont {F.}~\bibnamefont {Nori}}, \bibinfo {author} {\bibfnamefont
  {V.}~\bibnamefont {Macr{\`i}}},\ and\ \bibinfo {author} {\bibfnamefont
  {R.~L.}\ \bibnamefont {Franco}},\ }\href
  {https://doi.org/10.21468/SciPostPhys.18.2.067} {\bibfield  {journal}
  {\bibinfo  {journal} {SciPost Physics}\ }\textbf {\bibinfo {volume} {18}},\
  \bibinfo {pages} {067} (\bibinfo {year} {2025})}\BibitemShut {NoStop}%
\bibitem [{\citenamefont {Virtanen}\ \emph {et~al.}(2020)\citenamefont
  {Virtanen}, \citenamefont {Gommers}, \citenamefont {Oliphant}, \citenamefont
  {Haberland}, \citenamefont {Reddy}, \citenamefont {Cournapeau}, \citenamefont
  {Burovski}, \citenamefont {Peterson}, \citenamefont {Weckesser},
  \citenamefont {Bright}, \citenamefont {{van der Walt}}, \citenamefont
  {Brett}, \citenamefont {Wilson}, \citenamefont {Millman}, \citenamefont
  {Mayorov}, \citenamefont {Nelson}, \citenamefont {Jones}, \citenamefont
  {Kern}, \citenamefont {Larson}, \citenamefont {Carey}, \citenamefont {Polat},
  \citenamefont {Feng}, \citenamefont {Moore}, \citenamefont {VanderPlas},
  \citenamefont {Laxalde}, \citenamefont {Perktold}, \citenamefont {Cimrman},
  \citenamefont {Henriksen}, \citenamefont {Quintero}, \citenamefont {Harris},
  \citenamefont {Archibald}, \citenamefont {Ribeiro}, \citenamefont
  {Pedregosa},\ and\ \citenamefont {{van Mulbregt}}}]{virtanen2020}%
  \BibitemOpen
  \bibfield  {author} {\bibinfo {author} {\bibfnamefont {P.}~\bibnamefont
  {Virtanen}}, \bibinfo {author} {\bibfnamefont {R.}~\bibnamefont {Gommers}},
  \bibinfo {author} {\bibfnamefont {T.~E.}\ \bibnamefont {Oliphant}}, \bibinfo
  {author} {\bibfnamefont {M.}~\bibnamefont {Haberland}}, \bibinfo {author}
  {\bibfnamefont {T.}~\bibnamefont {Reddy}}, \bibinfo {author} {\bibfnamefont
  {D.}~\bibnamefont {Cournapeau}}, \bibinfo {author} {\bibfnamefont
  {E.}~\bibnamefont {Burovski}}, \bibinfo {author} {\bibfnamefont
  {P.}~\bibnamefont {Peterson}}, \bibinfo {author} {\bibfnamefont
  {W.}~\bibnamefont {Weckesser}}, \bibinfo {author} {\bibfnamefont
  {J.}~\bibnamefont {Bright}}, \bibinfo {author} {\bibfnamefont {S.~J.}\
  \bibnamefont {{van der Walt}}}, \bibinfo {author} {\bibfnamefont
  {M.}~\bibnamefont {Brett}}, \bibinfo {author} {\bibfnamefont
  {J.}~\bibnamefont {Wilson}}, \bibinfo {author} {\bibfnamefont {K.~J.}\
  \bibnamefont {Millman}}, \bibinfo {author} {\bibfnamefont {N.}~\bibnamefont
  {Mayorov}}, \bibinfo {author} {\bibfnamefont {A.~R.~J.}\ \bibnamefont
  {Nelson}}, \bibinfo {author} {\bibfnamefont {E.}~\bibnamefont {Jones}},
  \bibinfo {author} {\bibfnamefont {R.}~\bibnamefont {Kern}}, \bibinfo {author}
  {\bibfnamefont {E.}~\bibnamefont {Larson}}, \bibinfo {author} {\bibfnamefont
  {C.~J.}\ \bibnamefont {Carey}}, \bibinfo {author} {\bibfnamefont
  {{\.I}.}~\bibnamefont {Polat}}, \bibinfo {author} {\bibfnamefont
  {Y.}~\bibnamefont {Feng}}, \bibinfo {author} {\bibfnamefont {E.~W.}\
  \bibnamefont {Moore}}, \bibinfo {author} {\bibfnamefont {J.}~\bibnamefont
  {VanderPlas}}, \bibinfo {author} {\bibfnamefont {D.}~\bibnamefont {Laxalde}},
  \bibinfo {author} {\bibfnamefont {J.}~\bibnamefont {Perktold}}, \bibinfo
  {author} {\bibfnamefont {R.}~\bibnamefont {Cimrman}}, \bibinfo {author}
  {\bibfnamefont {I.}~\bibnamefont {Henriksen}}, \bibinfo {author}
  {\bibfnamefont {E.~A.}\ \bibnamefont {Quintero}}, \bibinfo {author}
  {\bibfnamefont {C.~R.}\ \bibnamefont {Harris}}, \bibinfo {author}
  {\bibfnamefont {A.~M.}\ \bibnamefont {Archibald}}, \bibinfo {author}
  {\bibfnamefont {A.~H.}\ \bibnamefont {Ribeiro}}, \bibinfo {author}
  {\bibfnamefont {F.}~\bibnamefont {Pedregosa}},\ and\ \bibinfo {author}
  {\bibfnamefont {P.}~\bibnamefont {{van Mulbregt}}},\ }\href
  {https://doi.org/10.1038/s41592-019-0686-2} {\bibfield  {journal} {\bibinfo
  {journal} {Nature Methods}\ }\textbf {\bibinfo {volume} {17}},\ \bibinfo
  {pages} {261} (\bibinfo {year} {2020})}\BibitemShut {NoStop}%
\bibitem [{\citenamefont {Lehoucq}\ \emph {et~al.}(1998)\citenamefont
  {Lehoucq}, \citenamefont {Sorensen},\ and\ \citenamefont
  {Yang}}]{lehoucq1998}%
  \BibitemOpen
  \bibfield  {author} {\bibinfo {author} {\bibfnamefont {R.~B.}\ \bibnamefont
  {Lehoucq}}, \bibinfo {author} {\bibfnamefont {D.~C.}\ \bibnamefont
  {Sorensen}},\ and\ \bibinfo {author} {\bibfnamefont {C.}~\bibnamefont
  {Yang}},\ }\href {https://doi.org/10.1137/1.9780898719628} {\emph {\bibinfo
  {title} {{{ARPACK Users}}' {{Guide}}}}},\ Software, {{Environments}}, and
  {{Tools}}\ (\bibinfo  {publisher} {{Society for Industrial and Applied
  Mathematics}},\ \bibinfo {year} {1998})\BibitemShut {NoStop}%
\bibitem [{\citenamefont {{des Cloizeaux}}(1960)}]{descloizeaux1960}%
  \BibitemOpen
  \bibfield  {author} {\bibinfo {author} {\bibfnamefont {J.}~\bibnamefont {{des
  Cloizeaux}}},\ }\href {https://doi.org/10.1016/0029-5582(60)90177-2}
  {\bibfield  {journal} {\bibinfo  {journal} {Nuclear Physics}\ }\textbf
  {\bibinfo {volume} {20}},\ \bibinfo {pages} {321} (\bibinfo {year}
  {1960})}\BibitemShut {NoStop}%
\bibitem [{\citenamefont {Shanks}(1955)}]{shanks1955}%
  \BibitemOpen
  \bibfield  {author} {\bibinfo {author} {\bibfnamefont {D.}~\bibnamefont
  {Shanks}},\ }\href {https://doi.org/10.1002/sapm19553411} {\bibfield
  {journal} {\bibinfo  {journal} {Journal of Mathematics and Physics}\ }\textbf
  {\bibinfo {volume} {34}},\ \bibinfo {pages} {1} (\bibinfo {year}
  {1955})}\BibitemShut {NoStop}%
\bibitem [{\citenamefont {Wynn}(1956)}]{wynn1956}%
  \BibitemOpen
  \bibfield  {author} {\bibinfo {author} {\bibfnamefont {P.}~\bibnamefont
  {Wynn}},\ }\href {https://doi.org/10.1090/S0025-5718-1956-0084056-6}
  {\bibfield  {journal} {\bibinfo  {journal} {Mathematics of Computation}\
  }\textbf {\bibinfo {volume} {10}},\ \bibinfo {pages} {91} (\bibinfo {year}
  {1956})}\BibitemShut {NoStop}%
\bibitem [{\citenamefont {Baker}\ and\ \citenamefont
  {{Graves-Morris}}(1996)}]{baker1996}%
  \BibitemOpen
  \bibfield  {author} {\bibinfo {author} {\bibfnamefont {G.~A.}\ \bibnamefont
  {Baker}}\ and\ \bibinfo {author} {\bibfnamefont {P.}~\bibnamefont
  {{Graves-Morris}}},\ }\href {https://doi.org/10.1017/CBO9780511530074} {\emph
  {\bibinfo {title} {Pad\'e {{Approximants}}}}},\ \bibinfo {edition} {2nd}\
  ed.,\ Encyclopedia of {{Mathematics}} and Its {{Applications}}\ (\bibinfo
  {publisher} {Cambridge University Press},\ \bibinfo {address} {Cambridge},\
  \bibinfo {year} {1996})\BibitemShut {NoStop}%
\bibitem [{\citenamefont {Meurer}\ \emph {et~al.}(2017)\citenamefont {Meurer},
  \citenamefont {Smith}, \citenamefont {Paprocki}, \citenamefont {{\v
  C}ert{\'i}k}, \citenamefont {Kirpichev}, \citenamefont {Rocklin},
  \citenamefont {Kumar}, \citenamefont {Ivanov}, \citenamefont {Moore},
  \citenamefont {Singh}, \citenamefont {Rathnayake}, \citenamefont {Vig},
  \citenamefont {Granger}, \citenamefont {Muller}, \citenamefont {Bonazzi},
  \citenamefont {Gupta}, \citenamefont {Vats}, \citenamefont {Johansson},
  \citenamefont {Pedregosa}, \citenamefont {Curry}, \citenamefont {Terrel},
  \citenamefont {Rou{\v c}ka}, \citenamefont {Saboo}, \citenamefont {Fernando},
  \citenamefont {Kulal}, \citenamefont {Cimrman},\ and\ \citenamefont
  {Scopatz}}]{meurer2017}%
  \BibitemOpen
  \bibfield  {author} {\bibinfo {author} {\bibfnamefont {A.}~\bibnamefont
  {Meurer}}, \bibinfo {author} {\bibfnamefont {C.~P.}\ \bibnamefont {Smith}},
  \bibinfo {author} {\bibfnamefont {M.}~\bibnamefont {Paprocki}}, \bibinfo
  {author} {\bibfnamefont {O.}~\bibnamefont {{\v C}ert{\'i}k}}, \bibinfo
  {author} {\bibfnamefont {S.~B.}\ \bibnamefont {Kirpichev}}, \bibinfo {author}
  {\bibfnamefont {M.}~\bibnamefont {Rocklin}}, \bibinfo {author} {\bibfnamefont
  {{\relax Am}.}~\bibnamefont {Kumar}}, \bibinfo {author} {\bibfnamefont
  {S.}~\bibnamefont {Ivanov}}, \bibinfo {author} {\bibfnamefont {J.~K.}\
  \bibnamefont {Moore}}, \bibinfo {author} {\bibfnamefont {S.}~\bibnamefont
  {Singh}}, \bibinfo {author} {\bibfnamefont {T.}~\bibnamefont {Rathnayake}},
  \bibinfo {author} {\bibfnamefont {S.}~\bibnamefont {Vig}}, \bibinfo {author}
  {\bibfnamefont {B.~E.}\ \bibnamefont {Granger}}, \bibinfo {author}
  {\bibfnamefont {R.~P.}\ \bibnamefont {Muller}}, \bibinfo {author}
  {\bibfnamefont {F.}~\bibnamefont {Bonazzi}}, \bibinfo {author} {\bibfnamefont
  {H.}~\bibnamefont {Gupta}}, \bibinfo {author} {\bibfnamefont
  {S.}~\bibnamefont {Vats}}, \bibinfo {author} {\bibfnamefont {F.}~\bibnamefont
  {Johansson}}, \bibinfo {author} {\bibfnamefont {F.}~\bibnamefont
  {Pedregosa}}, \bibinfo {author} {\bibfnamefont {M.~J.}\ \bibnamefont
  {Curry}}, \bibinfo {author} {\bibfnamefont {A.~R.}\ \bibnamefont {Terrel}},
  \bibinfo {author} {\bibfnamefont {{\v S}.}~\bibnamefont {Rou{\v c}ka}},
  \bibinfo {author} {\bibfnamefont {A.}~\bibnamefont {Saboo}}, \bibinfo
  {author} {\bibfnamefont {I.}~\bibnamefont {Fernando}}, \bibinfo {author}
  {\bibfnamefont {S.}~\bibnamefont {Kulal}}, \bibinfo {author} {\bibfnamefont
  {R.}~\bibnamefont {Cimrman}},\ and\ \bibinfo {author} {\bibfnamefont
  {A.}~\bibnamefont {Scopatz}},\ }\href {https://doi.org/10.7717/peerj-cs.103}
  {\bibfield  {journal} {\bibinfo  {journal} {PeerJ Computer Science}\ }\textbf
  {\bibinfo {volume} {3}},\ \bibinfo {pages} {e103} (\bibinfo {year}
  {2017})}\BibitemShut {NoStop}%
\bibitem [{\citenamefont {{The mpmath development team}}(2026)}]{mpmath}%
  \BibitemOpen
  \bibfield  {author} {\bibinfo {author} {\bibnamefont {{The mpmath development
  team}}},\ }\href@noop {} {\emph {\bibinfo {title} {Mpmath: A {{Python}}
  Library for Arbitrary-Precision Floating-Point Arithmetic (Version 1.4.0)}}}
  (\bibinfo {year} {2026})\BibitemShut {NoStop}%
\bibitem [{\citenamefont {Schiff}(1968)}]{schiff1968}%
  \BibitemOpen
  \bibfield  {author} {\bibinfo {author} {\bibfnamefont {L.~I.}\ \bibnamefont
  {Schiff}},\ }in\ \href@noop {} {\emph {\bibinfo {booktitle} {Quantum
  {{Mechanics}}}}}\ (\bibinfo  {publisher} {McGraw-Hill Inc.},\ \bibinfo {year}
  {1968})\ \bibinfo {edition} {3rd}\ ed.\BibitemShut {Stop}%
\bibitem [{\citenamefont {Lavagna}\ \emph {et~al.}(2025)\citenamefont
  {Lavagna}, \citenamefont {Carillo},\ and\ \citenamefont
  {Panella}}]{lavagna2025}%
  \BibitemOpen
  \bibfield  {author} {\bibinfo {author} {\bibfnamefont {L.}~\bibnamefont
  {Lavagna}}, \bibinfo {author} {\bibfnamefont {S.}~\bibnamefont {Carillo}},\
  and\ \bibinfo {author} {\bibfnamefont {M.}~\bibnamefont {Panella}},\ }\href
  {https://doi.org/10.1088/1402-4896/ae0a8f} {\bibfield  {journal} {\bibinfo
  {journal} {Physica Scripta}\ }\textbf {\bibinfo {volume} {100}},\ \bibinfo
  {pages} {102001} (\bibinfo {year} {2025})}\BibitemShut {NoStop}%
\bibitem [{\citenamefont {G.~Sleijpen}\ and\ \citenamefont {{Van der
  Vorst}}(1996)}]{g.sleijpen1996}%
  \BibitemOpen
  \bibfield  {author} {\bibinfo {author} {\bibfnamefont {G.~L.}\ \bibnamefont
  {G.~Sleijpen}}\ and\ \bibinfo {author} {\bibfnamefont {H.~A.}\ \bibnamefont
  {{Van der Vorst}}},\ }\href {https://doi.org/10.1137/S0895479894270427}
  {\bibfield  {journal} {\bibinfo  {journal} {SIAM Journal on Matrix Analysis
  and Applications}\ }\textbf {\bibinfo {volume} {17}},\ \bibinfo {pages} {401}
  (\bibinfo {year} {1996})}\BibitemShut {NoStop}%
\bibitem [{\citenamefont {Stathopoulos}\ and\ \citenamefont
  {McCombs}(2010)}]{stathopoulos2010}%
  \BibitemOpen
  \bibfield  {author} {\bibinfo {author} {\bibfnamefont {A.}~\bibnamefont
  {Stathopoulos}}\ and\ \bibinfo {author} {\bibfnamefont {J.~R.}\ \bibnamefont
  {McCombs}},\ }\href@noop {} {\bibfield  {journal} {\bibinfo  {journal} {ACM
  Transactions on Mathematical Software}\ }\textbf {\bibinfo {volume} {37}},\
  \bibinfo {pages} {21:1} (\bibinfo {year} {2010})}\BibitemShut {NoStop}%
\bibitem [{\citenamefont {Hernandez}\ \emph {et~al.}(2005)\citenamefont
  {Hernandez}, \citenamefont {Roman},\ and\ \citenamefont
  {Vidal}}]{hernandez2005}%
  \BibitemOpen
  \bibfield  {author} {\bibinfo {author} {\bibfnamefont {V.}~\bibnamefont
  {Hernandez}}, \bibinfo {author} {\bibfnamefont {J.~E.}\ \bibnamefont
  {Roman}},\ and\ \bibinfo {author} {\bibfnamefont {V.}~\bibnamefont {Vidal}},\
  }\href {https://doi.org/10.1145/1089014.1089019} {\bibfield  {journal}
  {\bibinfo  {journal} {ACM Transactions on Mathematical Software (TOMS)}\
  }\textbf {\bibinfo {volume} {31}},\ \bibinfo {pages} {351} (\bibinfo {year}
  {2005})}\BibitemShut {NoStop}%
\bibitem [{\citenamefont {Romero}\ and\ \citenamefont
  {Roman}(2014)}]{romero2014}%
  \BibitemOpen
  \bibfield  {author} {\bibinfo {author} {\bibfnamefont {E.}~\bibnamefont
  {Romero}}\ and\ \bibinfo {author} {\bibfnamefont {J.~E.}\ \bibnamefont
  {Roman}},\ }\href {https://doi.org/10.1145/2543696} {\bibfield  {journal}
  {\bibinfo  {journal} {ACM Transactions on Mathematical Software (TOMS)}\
  }\textbf {\bibinfo {volume} {40}},\ \bibinfo {pages} {13:1} (\bibinfo {year}
  {2014})}\BibitemShut {NoStop}%
\bibitem [{\citenamefont {{Helmich-Paris}}(2025)}]{helmich-paris2025}%
  \BibitemOpen
  \bibfield  {author} {\bibinfo {author} {\bibfnamefont {B.}~\bibnamefont
  {{Helmich-Paris}}},\ }\href {https://doi.org/10.1021/acs.jpca.5c04385}
  {\bibfield  {journal} {\bibinfo  {journal} {The Journal of Physical Chemistry
  A}\ }\textbf {\bibinfo {volume} {129}},\ \bibinfo {pages} {8228} (\bibinfo
  {year} {2025})}\BibitemShut {NoStop}%
\bibitem [{\citenamefont {Windom}\ and\ \citenamefont
  {Bartlett}(2023)}]{windom2023}%
  \BibitemOpen
  \bibfield  {author} {\bibinfo {author} {\bibfnamefont {Z.~W.}\ \bibnamefont
  {Windom}}\ and\ \bibinfo {author} {\bibfnamefont {R.~J.}\ \bibnamefont
  {Bartlett}},\ }\href {https://doi.org/10.1063/5.0139295} {\bibfield
  {journal} {\bibinfo  {journal} {The Journal of Chemical Physics}\ }\textbf
  {\bibinfo {volume} {158}},\ \bibinfo {pages} {134107} (\bibinfo {year}
  {2023})}\BibitemShut {NoStop}%
\bibitem [{\citenamefont {Wyatt}(1995)}]{wyatt1995}%
  \BibitemOpen
  \bibfield  {author} {\bibinfo {author} {\bibfnamefont {R.~E.}\ \bibnamefont
  {Wyatt}},\ }\href {https://doi.org/10.1103/PhysRevE.51.3643} {\bibfield
  {journal} {\bibinfo  {journal} {Physical Review E}\ }\textbf {\bibinfo
  {volume} {51}},\ \bibinfo {pages} {3643} (\bibinfo {year}
  {1995})}\BibitemShut {NoStop}%
\bibitem [{\citenamefont {Poirier}\ and\ \citenamefont
  {Carrington}(2001)}]{poirier2001}%
  \BibitemOpen
  \bibfield  {author} {\bibinfo {author} {\bibfnamefont {B.}~\bibnamefont
  {Poirier}}\ and\ \bibinfo {author} {\bibfnamefont {T.}~\bibnamefont
  {Carrington}, \bibfnamefont {Jr.}},\ }\href
  {https://doi.org/10.1063/1.1367396} {\bibfield  {journal} {\bibinfo
  {journal} {The Journal of Chemical Physics}\ }\textbf {\bibinfo {volume}
  {114}},\ \bibinfo {pages} {9254} (\bibinfo {year} {2001})}\BibitemShut
  {NoStop}%
\bibitem [{\citenamefont {Leininger}\ \emph {et~al.}(2001)\citenamefont
  {Leininger}, \citenamefont {Sherrill}, \citenamefont {Allen},\ and\
  \citenamefont {Schaefer~III}}]{leininger2001}%
  \BibitemOpen
  \bibfield  {author} {\bibinfo {author} {\bibfnamefont {M.~L.}\ \bibnamefont
  {Leininger}}, \bibinfo {author} {\bibfnamefont {C.~D.}\ \bibnamefont
  {Sherrill}}, \bibinfo {author} {\bibfnamefont {W.~D.}\ \bibnamefont
  {Allen}},\ and\ \bibinfo {author} {\bibfnamefont {H.~F.}\ \bibnamefont
  {Schaefer~III}},\ }\href {https://doi.org/10.1002/jcc.1111} {\bibfield
  {journal} {\bibinfo  {journal} {Journal of Computational Chemistry}\ }\textbf
  {\bibinfo {volume} {22}},\ \bibinfo {pages} {1574} (\bibinfo {year}
  {2001})}\BibitemShut {NoStop}%
\bibitem [{\citenamefont {Sleijpen}\ and\ \citenamefont
  {Wubs}(2004)}]{sleijpen2004}%
  \BibitemOpen
  \bibfield  {author} {\bibinfo {author} {\bibfnamefont {G.~L.~G.}\
  \bibnamefont {Sleijpen}}\ and\ \bibinfo {author} {\bibfnamefont {F.~W.}\
  \bibnamefont {Wubs}},\ }\href {https://doi.org/10.1137/S1064827599361059}
  {\bibfield  {journal} {\bibinfo  {journal} {SIAM Journal on Scientific
  Computing}\ }\textbf {\bibinfo {volume} {25}},\ \bibinfo {pages} {1249}
  (\bibinfo {year} {2004})},\ \Eprint
  {https://arxiv.org/abs/https://doi.org/10.1137/S1064827599361059}
  {https://doi.org/10.1137/S1064827599361059} \BibitemShut {NoStop}%
\end{thebibliography}%

\end{document}